%% file: ms.tex
\documentclass[11pt]{article}
\def\finalversion{}
\input{preamble}
\title{Faster than the West: agentic engineering of a\\ portable fast Fourier transform}
\author{Tobias Knopp}
\date{}

\begin{document}
\maketitle

\noindent Institute of Medical Engineering, University of L\"ubeck, Germany.
E-mail: tobias.knopp@uni-luebeck.de.
ORCID: \href{https://orcid.org/0000-0002-1589-8517}{0000-0002-1589-8517}

\begin{abstract}
\input{summary}
\end{abstract}

Research groups in many fields now hand the writing of scientific software to coding agents. Two
questions follow: can software built this way reach the quality of the best hand-engineered
libraries, and what part of the work remains with the domain expert? Answering them needs a
problem in which quality is measurable and the bar is high, and a complete record of how the
software was made.

The fast Fourier transform (FFT) computes the discrete Fourier transform of $n$ samples in
$\mathcal{O}(n\log n)$ operations\cite{cooley1965} and underlies signal processing, imaging and
the spectral solution of differential equations. Writing a fast one is a craft: the
best algorithm for a given length depends on its prime factors and on the vector units, caches
and cores of the machine. FFTW, the Fastest Fourier Transform in the
West\cite{frigo1998fftw,frigo2005fftw3}, met this with a compiler that generates its
kernels\cite{frigo1999genfft} and a planner that times candidate algorithms at run time, and it
has been the reference for more than two decades. Vendors add libraries for their own hardware
(Intel MKL, Apple vDSP, NVIDIA cuFFT), and VkFFT\cite{tolmachev2023vkfft} serves the graphics
processors of several vendors. Matching these libraries is therefore a severe test of
software written by an agent.

Artificial intelligence has so far improved small, isolated routines of such code. Automated
search found faster matrix multiplication schemes\cite{fawzi2022alphatensor}, sorting routines
that were merged into the LLVM standard library\cite{mankowitz2023alphadev} and faster
GPU kernels\cite{novikov2025alphaevolve,su2025cudal2}, and benchmarks of model-written code have
shown how easily a measured speed-up turns out to be an artefact of the
evaluation\cite{techcrunch2025sakana,zhang2026kernelbenchverified}. Coding agents have also built
complete systems, among them a C compiler\cite{carlini2026ccompiler} and FFT
libraries\cite{pureffts}, but none of these FFT libraries has, to the author's knowledge, been
measured on several platforms against the fastest library on each, and none comes with a record
of how it was made.

This article reports such a library and that record. FFTL (Fastest Fourier Transform in Lübeck)
was built from an empty repository by a coding agent (Claude Code) working with the author, a
researcher in Fourier methods, in about \val{proc_active_hours_round} hours of active work within
\val{proc_days} days up to its public release; the version measured here, v0.2.0, followed
\val{ph_p2_days} days later and includes \val{ph_ext_prs} pull requests from outside developers.
It is written in Julia\cite{bezanson2017julia},
whose code generation within the language lets one generator write the kernels for processors
and graphics processors; it is released under the MIT licence and was written without access to the source of
FFTW, which is licensed under the GPL. Every message, tool call, commit and measurement of its
development was kept.

In this case the agent did the engineering and took up the gaps that measurements against
competitors showed. The expert's most frequent contribution was checking the agent's work. Few of
the expert's decisions chose what to measure against, but these decided where the agent's effort
went.

\section*{Results}

\subsection*{One package for every platform}

\begin{figure}[H]
  \centering
  \begin{minipage}[t]{\textwidth}
    \textbf{a}\par\smallskip
    \includegraphics[width=\textwidth]{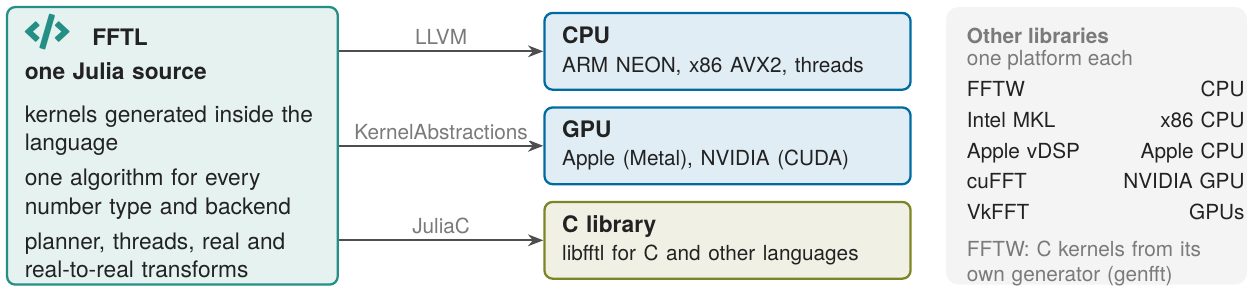}\par\medskip
    \textbf{b}\par\smallskip
    \includegraphics[width=\textwidth]{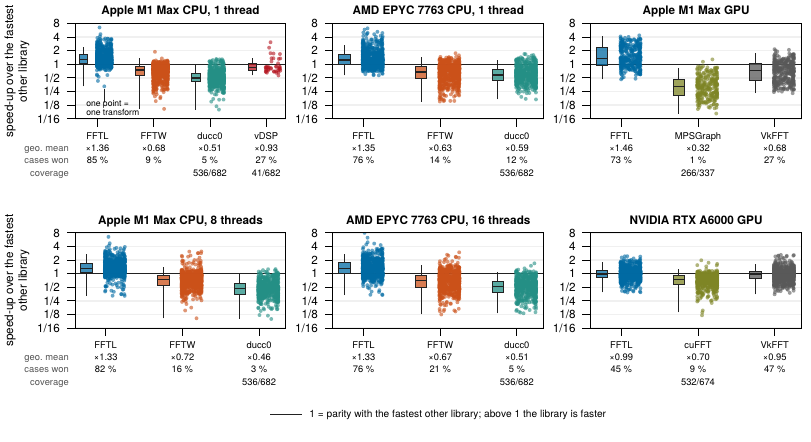}
  \end{minipage}
  \caption{\textbf{Every library against its best counterpart.} \textbf{a}, One Julia package, with one
  kernel generator, yields the CPU kernels (through LLVM), the GPU kernels (through KernelAbstractions.jl) and a C library
  (through JuliaC); established libraries each serve one kind of hardware (Intel MKL is shown
for context and was not measured). \textbf{b}, One panel per
  platform, one column per library. Each point is one case (transform kind, length and precision),
  not a repeated measurement: its speed-up is the time of the fastest other library
  divided by the library's own time, so values above 1 are cases the library wins and values below 1
  cases it loses (log scale). Boxes show the quartiles and the median, whiskers reach the most
  extreme points within 1.5 times the interquartile range. The table under each column gives the
  geometric mean of the speed-up, the share of cases won and, where it is incomplete, the coverage:
  cases the library computes out of the panel's cases. A library with partial coverage is compared on its own subset; ducc0 is measured
  for complex, real-input and Hartley transforms; its cosine and sine transforms are not in the
  benchmark harness. Same data, competitors and thread rule (each library at its better thread setting) as Fig.~\ref{fig:speedup}: measurement
  campaign of FFTL v0.2.0, \val{fig1_dates}, \val{fig1_rounds} rounds per case.}
  \label{fig:dominance}
\end{figure}

FFTL computes complex, real-input and all eleven real-to-real transforms defined by FFTW (cosine,
sine and Hartley transforms) of any length and in any number of dimensions, in single and double
precision with vectorised kernels and threads, and in other floating-point types at their own
precision. The same Julia package runs on ARM and x86 processors and, through
KernelAbstractions.jl\cite{churavy2026ka}, on Apple and NVIDIA graphics processors, and it
compiles into a C library with FFTW's interface (Fig.~\ref{fig:dominance}a, Methods). Processors
and graphics processors share the factorisation, the interface and the kernel generator, which
writes the butterflies for both; they differ in execution: vectorised stages, cache blocks and
threads on the processor, multi-stage kernels in on-chip memory on the graphics processor. Coverage on
every platform matters for programs that need a cosine or sine transform on a
graphics processor:
cuFFT and Apple's library offer none, and VkFFT offers the cosine transforms of types I to IV
but no sine or Hartley transforms\cite{tolmachev2023vkfft}. Without FFTL, a program that is to
run on all these platforms depends on a different library for each, and FFTW, the usual choice on
processors, requires a program distributed with it to be released under the GPL unless a
commercial licence is bought. FFTL replaces them with a single dependency under the permissive MIT
licence.

\subsection*{Faster on three platforms, on a par with VkFFT on the fourth}

\begin{figure}[H]
  \centering
  \includegraphics[width=\textwidth]{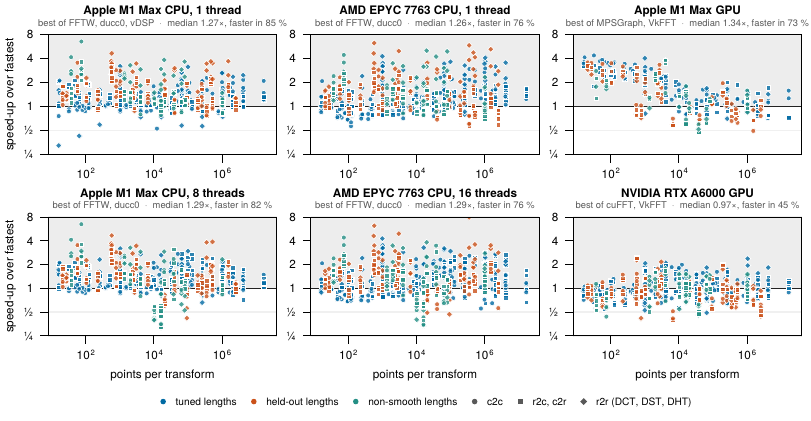}
  \caption{\textbf{Speed-up over transform size.} Speed-up of FFTL over the fastest other library
  on each platform, one marker per transform and precision (out of place; shape: transform kind;
  colour: tuned lengths, held-out lengths drawn at random after the public release and never used
  for tuning, and non-smooth lengths with a prime factor above 31). Competitors as in Fig.~\ref{fig:dominance}: on the CPUs the fastest of FFTW (planned in MEASURE mode, Methods), ducc0
  and, on the M1 single-thread panel, vDSP; on the Apple GPU the faster of Apple's MPSGraph FFT
  (through Metal.jl) and VkFFT (per call, not batched); on the NVIDIA GPU the faster of cuFFT and
  VkFFT. Above 1 (shaded), FFTL is faster. In the
  multi-thread panels each library is timed at its better setting, the multi-thread count or one thread.
  Each value is the median over interleaved rounds; two identical FFTL runs differ by
  \val{fig1_m1t1_aa} (M1, 1 thread), \val{fig1_m1t8_aa} (M1, 8 threads), \val{fig1_epyct1_aa} (EPYC,
  1 thread) and \val{fig1_epyct16_aa} (EPYC, 16 threads), \val{fig1_m1gpu_aa} (Apple GPU) and \val{fig1_a6000_aa}
  (NVIDIA GPU) in the median over cases (A/A band). All panels: measurement campaign of FFTL
  v0.2.0, \val{fig1_dates}, \val{fig1_rounds}
  rounds per case, FFTW built natively for each machine (NEON on the M1, AVX2 on the EPYC), GPU
  libraries after a warm-up, the A6000's host process pinned to one core. The EPYC multi-thread
  panel uses \val{fig1_epyct16_threads} threads, a count chosen without a particular reason; with
  \val{fig1_epyct32_threads} threads, also measured, FFTL was faster in \val{fig1_epyct32_faster}
  of the cases (Extended Data Table~\ref{tab:families}).}
  \label{fig:speedup}
\end{figure}

Each library was compared, case by case, with the fastest of the others on the same platform: over
complex, real and real-to-real transforms in one to three dimensions, in single and double precision
(single only on the Apple graphics processor), including
held-out sizes drawn at random after the public release and lengths with a large prime factor
(Methods). By this
strict standard FFTL was faster than the fastest other library in \val{fig1_cpu_faster_range}
of the cases on the two processors (Apple M1 Max and AMD EPYC, with one thread and with 8 and 16
threads), in \val{fig1_m1gpu_faster} on the Apple graphics processor and in
\val{fig1_a6000_faster} on the NVIDIA graphics processor (Fig.~\ref{fig:speedup}; each panel
gives its median speed-up). Against each competitor alone (Extended Data
Table~\ref{tab:h2h}), FFTL was faster than FFTW in \val{h2h_m1t1_fftw_measure_faster} (M1) and
\val{h2h_epyct1_fftw_measure_faster} (EPYC) of the cases with one thread and faster than cuFFT in
\val{h2h_a6000_cufft_faster}. Against VkFFT on the NVIDIA graphics processor it was level (median
\val{h2h_a6000_vkfft_median}): ahead in double precision (\val{h2h_a6000_vkfft_64_median}) and
behind in single precision (\val{h2h_a6000_vkfft_32_median}).

On the processors, the held-out sizes answer the objection that FFTL was tuned on its
benchmark: with one thread it was faster in \val{fig1_m1t1_heldout_faster} (M1) and
\val{fig1_epyct1_heldout_faster} (EPYC) of them, against \val{fig1_m1t1_tuned_faster} and
\val{fig1_epyct1_tuned_faster} of the tuned sizes. On the graphics processors the held-out sizes
fared worse than the tuned ones (\val{fig1_m1gpu_heldout_faster} against
\val{fig1_m1gpu_tuned_faster} on the M1 Max, \val{fig1_a6000_heldout_faster} against
\val{fig1_a6000_tuned_faster} on the A6000; Extended Data Table~\ref{tab:families}). Here the objection partly holds: the rules that choose the GPU
passes were tuned on fewer sizes and generalise less well.

For a user, being rarely far behind matters as much as being often ahead. FFTL reached at least 80\,\% of the fastest library's speed in
\val{fig1_cpu_within80_range} of the cases on the processors, in \val{fig1_m1gpu_within80} on the
Apple and \val{fig1_a6000_within80} on the NVIDIA graphics processor, and it is the only library in
the comparison that runs on all four platforms and computes every case on each (Fig.~\ref{fig:dominance}b). FFTW, the
default choice on processors, reached 80\,\% of the fastest in \val{fig1_cpu_fftw_within80_range}
of those cases. Where FFTL is behind, it is mainly on the NVIDIA graphics processor: in single precision (median
\val{h2h_a6000_vkfft_32_median} against VkFFT) and on the held-out sizes (median
\val{fig1_a6000_heldout_median} against the fastest). The speed did not cost accuracy: in
every case of the one-thread and GPU runs FFTL's error was at most \val{acc_fftl_max} times the machine epsilon, and on the
graphics processors in single precision its median error was the smallest of all libraries
compared (Supplementary Section~S2).

\subsection*{What the agent did}

\begin{figure}[H]
  \centering
  \includegraphics[width=\textwidth]{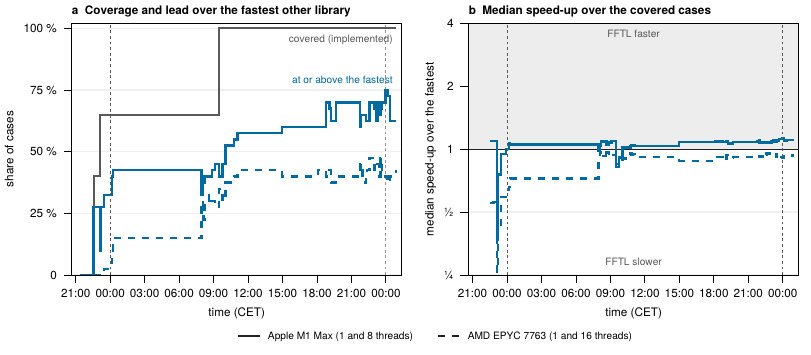}
  \caption{\textbf{Trajectory.} A fixed set of \val{fig2_cases} cases (complex, real and
  real-to-real transforms) run on each of the \val{fig2_commits} commits
  of the FFTL.jl history up to \val{fig2_last_commit_date} that change its source, on the Apple M1 Max (solid; 1 and 8 threads)
  and the AMD EPYC 7763 (dashed; 1 and 16 threads). \textbf{a}, Share of cases
  the commit can compute (grey line) and share in which FFTL is at least as fast as the fastest of
  FFTW (MEASURE), ducc0 and, on the M1, vDSP (blue lines). \textbf{b}, Median speed-up over the
  fastest of these libraries, over the cases the commit can compute; above 1 (shaded), FFTL is
  faster. Thin vertical lines: midnight. Every
  library, FFTL included, is timed at its better thread setting per case. M1: measured on
  \val{fig2_date}, \val{fig2_rounds} per commit, load average \val{fig2_load} on ten cores,
  competitors with FFTW built natively; on the same set
  v0.2.0 was at or above the fastest in \val{fig2_release_faster} of the cases (median
  \val{fig2_release_median}). EPYC: measured on \val{fig2_epyc_date} on a shared host, load average
  \val{fig2_epyc_load} on 128 cores, \val{fig2_epyc_rounds} per commit.}
  \label{fig:trajectory}
\end{figure}

FFTL grew out of work with the same agent on NFFT.jl\cite{knopp2023nfft}, whose remaining gaps lay
inside the FFT it called. The author's opening instructions were three: MIT licence, no GPL source
read, faster than FFTW. The agent benchmarked the existing libraries, proposed a new package
rather than extending the MIT-licensed FFTA.jl\cite{ffta}, and \val{evt_start_to_first_faster_min}
minutes after the session began reported a first measurement in which a prototype was faster than
FFTW, on powers of two with one thread, on a loaded machine and with the best factorisation found
by exhaustive search: a sign that the target was within reach, not that it was met. The architecture was the agent's: self-sorting chains of passes\cite{cochran1967,vanloan1992}
with kernels generated for each radix, a design it kept throughout. The first evening produced
complex transforms of any length; the second day added real and real-to-real transforms and, at
the author's request, the GPU path (Supplementary Section~S3).
Figure~\ref{fig:trajectory} follows the speed over this history. On the M1 the median case
reached parity with the fastest other library on the first evening; at the end of this history
FFTL was at or above the fastest in \val{fig2_final_faster} of the cases on the M1 and
\val{fig2_epyc_final_faster} on the EPYC, and v0.2.0 in \val{fig2_release_faster} on the M1.

\begin{figure}[H]
  \centering
  \includegraphics[width=\textwidth]{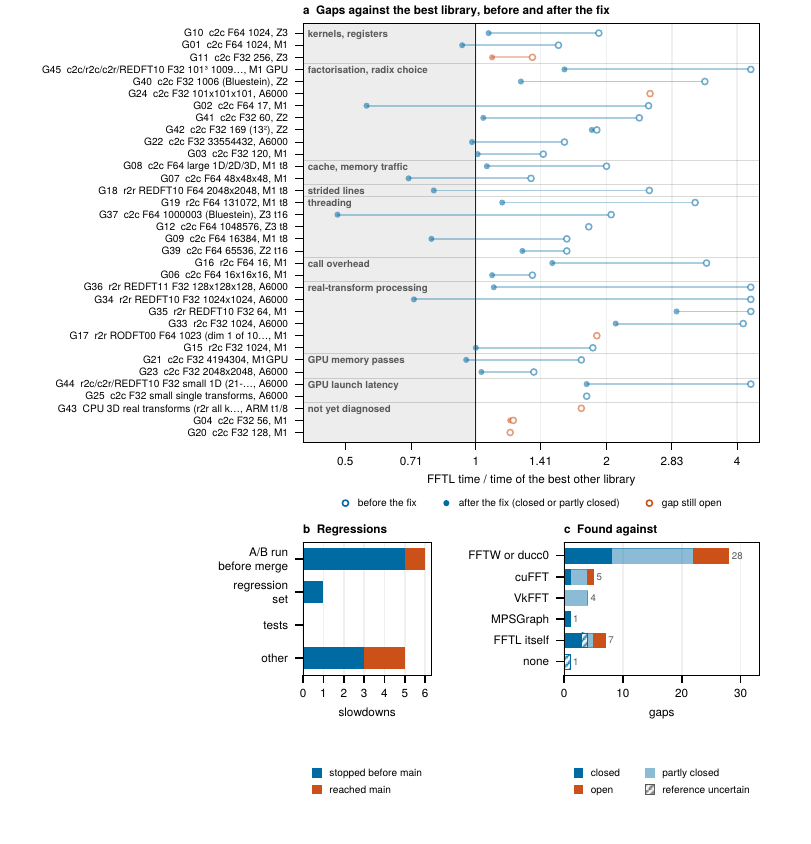}
  \caption{\textbf{Closing the gaps.} \textbf{a}, Each performance gap against the best other
  library recorded during development, as the ratio of FFTL's time to that library's time
  (below 1, shaded: FFTL is faster), before the fix (open circle) and after it (filled circle),
  grouped by the measured cause. Blue: closed or partly closed; orange: still open, with a filled
  circle where a fix was tried; a gap recorded over several cases is shown by its worst case. Of
  \val{fig4_gaps_ratio_best} gaps, \val{fig4_gaps_closed} are closed,
  \val{fig4_gaps_partly} partly closed and \val{fig4_gaps_open} open. \textbf{b}, Changes that
  made some case slower, by how they were caught; \val{fig4_regressions_not_main} of
  \val{fig4_regressions} never reached the main branch. \textbf{c}, All \val{fig4_found_total}
  recorded gaps, including those measured against FFTL's own transforms, by the reference whose
  measurement revealed them and by state; hatched
  where the reference was not recorded at the time. Panel a shows the subset with a ratio against
  the best other library. Values as recorded during development; lighter markers: measured on a
  loaded machine. Note that panel a uses FFTL's time over the other library's time, the inverse
  of the speed-up in Figs.~\ref{fig:dominance} and \ref{fig:speedup}. Labels: M1, Apple M1 Max;
  Z3, AMD EPYC 7763 (Zen~3); Z2, AMD EPYC 7702 (Zen~2), a development machine not used in the
  campaign; A6000 and M1 GPU, the graphics processors; t8, t16, thread counts; r2r kinds by FFTW's
  names (REDFT10, DCT-II; REDFT11, DCT-IV; RODFT00, DST-I).}
  \label{fig:gaps}
\end{figure}

The agent's own benchmark runs found the performance gaps, which it recorded in a ledger (Methods),
and it located their causes and closed or narrowed \val{fig4_gaps_narrowed} of the \val{fig4_gaps_ratio_best} recorded against the best
other library (Fig.~\ref{fig:gaps}a). What decided which weaknesses counted as gaps was what they
were measured against. A weakness of the GPU path, real-to-real transforms several times slower
than FFTL's own complex transform of the same size, was recorded and left alone for
\val{fig4_g29_wait_h} hours, while these transforms counted as a feature that cuFFT and Apple's
library lack. When the author added VkFFT, which offers them too, to the benchmark, the same
weakness reappeared as a gap against a competitor, and work on it began \val{fig4_g34_wait_min}
minutes later. Of \val{fig4_found_total} recorded gaps, \val{fig4_found_competitor} were found against
a competing library, \val{fig4_found_own} against FFTL's own transforms and \val{fig4_found_none} without a recorded
reference (Fig.~\ref{fig:gaps}c); a weakness that no
competitor exposed was easily read as a feature.

\subsection*{What the author did}

\begin{figure}[H]
  \centering
  \includegraphics[width=\textwidth]{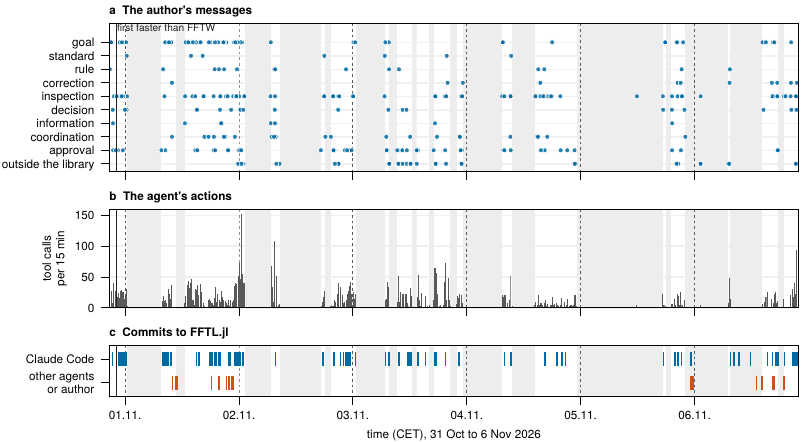}
  \caption{\textbf{Anatomy of the collaboration.} \textbf{a}, Each message of the author to the
  coding agent, placed by its primary function in the codebook (Supplementary Information; first coder, Methods);
  the \val{fig3_messages} messages up to the public release that the first coder coded. \textbf{b}, Tool calls of the agent (running code, benchmarks,
  tests, file edits, version control) per 15 minutes. \textbf{c}, Commits to the FFTL.jl main
  branch up to the end of the last session on the day of the release: \val{fig3_commits_claude} by the Claude Code session and \val{fig3_commits_other} without its
  co-author line in the commit message. Of these, \val{proc_commits_other_oc_run} fall into runs of opencode agents that the
  Claude Code session started for delegated tasks (C library, precompilation, CUDA tuning),
  \val{proc_commits_other_oc_interactive} into sessions in which the author worked through opencode
  with open-weight models, and \val{proc_commits_other_oc_none} into neither, which are left
  unattributed. Attribution is by time. Grey bands: the Claude
  Code session was idle for more than an hour. Vertical line: the first measurement ahead of FFTW.}
  \label{fig:anatomy}
\end{figure}

The author's messages were coded by function (Methods, Fig.~\ref{fig:anatomy}). The most frequent
function was inspection: asking why a case was slower, asking for a measurement, or questioning a
claim of the agent, in \val{cod_all_inspection_pct} and \val{codhaiku_all_inspection_pct} of the
messages about the library in two independent codings. Goals (\val{cod_all_goal_pct} and
\val{codhaiku_all_goal_pct}) and approvals (\val{cod_all_approval_pct} and
\val{codhaiku_all_approval_pct}) followed; decisions between options the agent had laid out were
less frequent. Messages that chose a standard of comparison, a competing library, a set of cases or a
machine, were rare (\val{cod_all_standard_pct} and \val{codhaiku_all_standard_pct}), but they set
what the agent optimised: VkFFT as a competitor, the rule that every library runs at its better
thread setting and the held-out sizes were the author's requests, documented in the
transcripts; with so few messages of this kind, this rests on these episodes, not on the coding. The competitors, the metrics and the cases thus acted as the specification. After the
public release the share of inspections rose (\val{cod_ph1_inspection_pct} to
\val{cod_ph2_inspection_pct} and \val{codhaiku_ph1_inspection_pct} to
\val{codhaiku_ph2_inspection_pct}): the library was in place, and the work turned to checking it.

Beyond checking, the author supplied completeness and goals the agent did not set itself. The
agent tended to finish one part and move on, for instance building the GPU path for complex
transforms only, and had to be reminded that every transform kind belongs on every platform. The C
library was the author's request, and so were the quality standards carried over from NFFT.jl:
code that the Julia compiler can trim into a standalone library, and a working method in which
notes hand over context between sessions and agents (Supplementary Section~S5).

Three layers of checking caught different errors. Of \val{fig4_regressions} changes that made some case
slower, an A/B comparison before merging and the regression set stopped
\val{fig4_reg_harness_stopped} before they reached the main branch, \val{fig4_reg_other_stopped}
more were caught in other ways, and the tests caught none (Fig.~\ref{fig:gaps}b). A review of the
code as a whole by \val{rev_reviews} agents with fresh context found \val{rev_bugs} bugs in paths
that no test exercised, among them a race that returned wrong results for threaded real
transforms of lengths with a large prime factor. The author's questions caught overstated claims: after reading
the code on the first evening, the author asked how a transform of \val{tl_question_src_lines} lines could
be the fastest in the world, and the agent narrowed its claim to one machine, one thread and
complex data (Supplementary Section~S5).

\subsection*{Outside developers found what the benchmarks hid}

After the public release on \val{ph_release_date}, \val{ph_ext_people} outside developers
contributed \val{ph_ext_prs} pull requests, the first \val{ph_first_ext_hours} hours after the
submission to Julia's package registry, and two weaknesses came to light that the author's choice
of benchmarks and machines had hidden. The author of another pure-Julia FFT\cite{pureffts} found that package
faster on lengths that combine a smooth part with a large prime factor, a kind of length that
FFTL's benchmark set did not contain. On \val{ph_ns_lengths} such lengths with one thread, on a
development machine with an AMD EPYC 7702 (Zen~2), FFTL reached \val{ph_ns_t1_fftl_before} of
the fastest library's speed in the geometric mean, and FFTW was faster than FFTL
on \val{ph_ns_t1_fftw_beats_fftl_before} of them, so the gap would have shown against FFTW had
they been measured. The author and the agent raised FFTL to \val{ph_ns_t1_fftl_after} the same
day: the agent closed the gap as soon as a measurement showed it, but finding it took a reference
from outside. The second weakness was a missing code path for AVX-512, which none of the
author's machines supports; a developer with such hardware contributed it. No AVX-512 machine is
measured here.

\subsection*{Not a recall of FFTW}
FFTW was very likely part of the model's training data, so a fast FFT written by the model could
be FFTW recalled rather than engineered. A separate agent compared FFTL with FFTW's source while
keeping that source away from the development (Methods). FFTL is built differently at its core: it
chooses its plans by a fixed rule instead of measuring candidates, chains self-sorting passes
instead of recursive plans, and generates its kernels without FFTW's simplifier. That agent
listed \val{sim_src_details} implementation details that appear in FFTW's source but in none of
its publications, details that FFTL could only have taken from memory. None of the planner and
real-transform details occurs in FFTL, and only \val{sim_src_generator_current_partly} of the
\val{sim_src_generator_n} generator details in part; the \val{sim_src_current_present} present
and \val{sim_src_current_partly} partial matches are common instruction idioms and table
conventions with independent public sources. A second reading by a model of another family, with a list of
\val{sim2_details} details of its own, found no planner detail in FFTL either. In a literal comparison, weak across languages, FFTL shares a smaller
fraction of token sequences with FFTW than independent library pairs share with each other (\val{sim_fp_share} against
\val{sim_fp_control_share_range}), its longest shared sequence lies within their range, and no
comment is shared. The record contains one trace of training knowledge, the name of an
undocumented FFTW function in a comment of the C header. Elements FFTL shares with the
permissively licensed ducc0 and pocketfft arose independently according to the transcripts and
are credited (Supplementary Section~S4).

\section*{Discussion}

In about \val{proc_active_hours_round} hours of active work up to its public release, a coding
agent guided by one domain expert built a library that, \val{ph_p2_days} days and
\val{ph_ext_prs} outside contributions later, is faster than the fastest of the libraries measured
in most cases on two processor families and an Apple graphics processor, and on a par with VkFFT
on an NVIDIA graphics processor. The agent did the engineering; the expert's part was smaller in volume and different in
kind: few decisions on what to measure against, frequent checks, completeness and goals the agent
did not set itself. At API list prices, the model use up to the release would have cost
\val{cost_total_usd} US dollars (Methods).

Storey has argued that generative AI may lower technical debt while raising cognitive debt, the
loss of shared understanding of a system, and intent debt, the loss of explicit goals and
constraints\cite{storey2026debt}. In FFTL's development the intent lived in artefacts the agent
read in every session: the rules of the workspace, the log of decisions, the ledger of gaps, the
provenance notes and, most effectively, the benchmark harness, which is intent in executable form.
The agent's work followed it closely. Against cognitive debt stood the expert's checking and
reading of the code. Outside developers contributed working changes within days of the release,
which suggests that the code can be understood by people who did not write it; it does not show
how the library will fare over years of maintenance.

Two features of Julia were used throughout: code generation within the language, which let
one generator produce kernels for processors and graphics processors, and a live Julia session in
which the agent tried, checked and timed code without restarting (Methods). Whether the same would
work as well in Rust or C++ was not tested; the division of labour between expert and agent is
not tied to a language, but this too is untested.

The study has clear limits. It is one case with one expert who knows the field. The author's messages were coded by two language models, one
of the same family as the development agent, without a human coder; they agreed moderately on what
a message did and poorly on who took the initiative, so no result rests on initiative. The model
may have seen FFTW during training; FFTL is built differently, and the details of FFTW's source it
shares are common idioms with independent public sources, but recalled ideas cannot be excluded. An independent
replication, by another expert or with another agent, would show how much of the result depends
on this pair.

When agents do most of the engineering, the scarce work moves to deciding what to compare
against, checking claims, and keeping goals and constraints where the agent reads them. Benchmark
suites with strong competitors and cases chosen in advance, and a record of how the code came
about, may become as much a part of a numerical library as its tests.

\section*{Methods}

FFTL.jl is a Julia\cite{bezanson2017julia} package under the MIT licence. Its only run-time
dependencies are AbstractFFTs.jl (the plan interface shared with FFTW.jl), SIMD.jl (explicit
vector types), PrecompileTools.jl and Preferences.jl; KernelAbstractions.jl\cite{churavy2026ka}
is a weak dependency that enables the GPU path. The code was written without access to GPL
code: FFTW, KFR and the GPL parts of ducc0 were never opened, and FFTW enters this work only as a
benchmark competitor and through its publications\cite{frigo1998fftw,frigo1999genfft,frigo2005fftw3}.
Permissively licensed FFT codes (pocketfft\cite{pocketfft}, the BSD part of
ducc0\cite{ducc0}, RustFFT\cite{rustfft}, FFTA.jl\cite{ffta}) could be read. The algorithms below are textbook material\cite{cooley1965,cochran1967,vanloan1992,bailey1990,bluestein1970};
what FFTL adds is how they are combined and generated for each processor.

\subsection*{Implementation}

FFTL computes a length $n = R_1\cdots R_K$ by a chain of radix stages in the self-sorting
(Stockham) formulation\cite{cochran1967,vanloan1992}, in which every stage writes its output in the
order the next one reads; a transform along a strided dimension is the same chain with the lanes
as an inner index, so multidimensional transforms need no transposition. The kernels of the
stages (codelets) are produced, when first compiled, by a symbolic generator of \val{tl_codegen_lines} lines of
Julia, which exploits the symmetry of odd prime radices to halve their multiplications and folds
multiplications by $\pm\mathrm{i}$ into additions; scheduling and register allocation are left to
LLVM. Prime factors up to 73 are handled by codelets or looped prime stages; for a larger prime
factor the smooth part of the length is split off and Bluestein's algorithm\cite{bluestein1970} is
applied to the rest. Transforms larger than the caches run in cache-sized blocks of lanes and, for
a single long line, by the four-step algorithm\cite{bailey1990}, so that each dimension costs about
one pass over memory. Real-input transforms use a complex transform of half the length, and
real-to-real transforms complex or real transforms with pre- and
post-processing\cite{makhoul1980}. Plans follow a fixed rule on the factorisation and the cache
geometry instead of timing candidates; on the M1 the rule came within
\val{heuristic_bruteforce_gap_pct} of the best radix sequence found by exhaustive search. On
graphics processors the same generator emits the kernels through KernelAbstractions.jl; lengths
with a large prime factor $p$ use Rader's algorithm when $p-1$ has no prime factor above 13 and a
fused Bluestein kernel otherwise, and short real transforms run in a single kernel launch. The C
library libfftl is compiled from the package with JuliaC in trimmed mode and offers FFTW's C and
Fortran interfaces. Supplementary Section~S1 describes each part in
detail.

\subsection*{Benchmark protocol}

The speed and accuracy results of Figs.~\ref{fig:dominance} and \ref{fig:speedup}, the Extended
Data tables and Supplementary Section~S2 come from the campaign tier of the
package's benchmark harness, run from 15 to 16 November 2026 on FFTL v0.2.0 (the package code of
every run is identical to the release; each result file records the commit). The development
trajectory (Fig.~\ref{fig:trajectory}) was measured separately and is described with the figure;
the gaps (Fig.~\ref{fig:gaps}) and the non-smooth lengths after the release were measured during
development, partly on a development machine with an AMD EPYC 7702 (Zen~2), and are given as
recorded.

\paragraph{Machines.}
CPU: an Apple M1 Max (eight performance and two efficiency cores, 128-bit NEON with the ARMv8.3
complex-number instructions) under macOS, and a two-socket AMD EPYC 7763 server (Zen~3, AVX2, no
AVX-512) under Linux. GPU: the M1 Max GPU (Metal) and an NVIDIA RTX A6000 (CUDA). All runs used Julia 1.13.3; the Mac ran macOS 15, the Linux server
Ubuntu 24.04 with GCC 13.3 and the NVIDIA driver 615.71 (CUDA 13.4); VkFFT was version 1.3.4.
Every result file records machine, load average, thread count, library builds and the FFTL
commit.

\paragraph{Load and pinning.}
The EPYC and the A6000 sit in shared servers, so their runs could not be taken on idle machines
(1-minute load average \val{bench_load_epyc} on the EPYC's 128 cores and \val{bench_load_a6000}
on the A6000's host during the runs); the M1 Max ran with background load of \val{bench_load_m1}
(CPU) and \val{bench_load_m1gpu} (GPU). On Linux, runs are pinned with \texttt{taskset} to physical
cores of one socket, the GPU run to a core on the GPU's NUMA node; on macOS the processes are not
pinned. The A/A pair below measures what this noise does to a comparison.

\paragraph{Timing.}
All transforms are out of place on arrays of normally distributed random values with a fixed
seed. Plans are created before timing; plan time is recorded separately. All libraries of a run
share one process per thread count and are measured in seven rounds with alternating order, so
that drifts of clock and load affect all of them alike. On a CPU, a round of one library and case
takes the fastest of repeated samples within 0.2\,s, each sample timing enough back-to-back calls
to last at least 50\,\textmu s; on a GPU, a round is the median of seven samples of back-to-back
transforms after 50\,ms of the same transform as warm-up, with one blocking synchronisation per
sample, which measures throughput including launch cost. The value of a case is the median over
the rounds. Thread counts 1 and 8 (M1) and 1, 16 and 32 (EPYC) are measured for all libraries; in
the multi-thread panels each library, FFTL included, counts at its better setting per case, one
thread or all, so that no library is charged for spreading a small transform over many threads.

\paragraph{A/A pair.}
A second FFTL plan on its own arrays runs as an extra library in every round, interleaved with the
others. Its ratio to the first is what ``no difference'' looks like on that machine; the median
over cases of its 95\,\% bootstrap interval was \val{fig1_m1t1_aa} on the M1 Max at one thread
(\val{fig1_m1t8_aa} at eight), \val{fig1_epyct1_aa} on the EPYC at one thread
(\val{fig1_epyct16_aa} at 16, \val{fig1_epyct32_aa} at 32), \val{fig1_m1gpu_aa} on the M1 Max GPU
and \val{fig1_a6000_aa} on the A6000.

\paragraph{Competitors at their fastest fair setting.}
FFTW\cite{frigo2005fftw3} version 3.3.11 through FFTW.jl, built natively on each processor (NEON on the
M1 Max; SSE2, AVX and AVX2 on the EPYC) instead of the generic binary of FFTW\_jll, with plans
made in MEASURE mode (PATIENT, whose planning takes minutes to hours, is not used; FFTW's planning time is reported in Supplementary
Section~S1). FFTW runs its own worker threads with the same thread count;
FFTW.jl's alternative of running them as Julia tasks is switched off. ducc0\cite{ducc0} is compiled from its
source with native CPU flags and called through its public C++ header; for one-dimensional
transforms each case takes the faster of a plan made once and ducc0's free function, while
multidimensional transforms and the Hartley transform use the array interface, which has no plan.
Apple vDSP is measured on the M1 Max for the cases it supports: one-dimensional c2c transforms in
single and double precision and DCT-II in single precision, of lengths $f\cdot 2^k$ with $f \in \{1,3,5,15\}$. On GPUs: cuFFT
through its C interface, VkFFT\cite{tolmachev2023vkfft} on CUDA and Metal, each in a harness of
its own with the same warm-up and timing, and Apple's MPSGraph FFT (single precision only) through
the plans of Metal.jl, which are built on it.

\paragraph{Cases.}
The case set covers c2c, r2c/c2r and r2r; one to three dimensions; powers of two, smooth
non-powers of two and lengths with large prime factors; Float32 and Float64; sizes from in-cache
to well beyond the last-level cache, including grid sizes typical of oversampled non-equispaced FFTs (2D
$512^2$--$2048^2$, 3D $128^3$--$256^3$). Because the radix heuristic and the GPU pass rules were tuned on measured
sizes, a held-out set of sizes is drawn at random (fixed seed) from the same ranges as the tuned
sizes, excluding those, and reported separately. It was drawn on 10 November 2026, four days after
the public release and five days before v0.2.0, is committed with the benchmark harness and was
not used for tuning.
Non-smooth lengths (a prime factor above 31) form a third class.

\paragraph{Accuracy.}
With every timed case the harness records the error of each library's output against FFTW in
double precision on the same input, $\max_k \lvert y_k - y_{\mathrm{ref},k}\rvert / \max_k
\lvert y_{\mathrm{ref},k}\rvert$, for FFTL and the competitors alike; a case counts only if all
libraries stay below $10^{-4}$ (single) or $10^{-10}$ (double precision). The largest error over
the rounds is reported in units of the machine epsilon of the precision. In double precision the
reference has the same precision as the result, so the value bounds the sum of both errors; FFTW
itself is then left out.

\paragraph{Statistics.}
Speed is reported per case as the ratio of the competitor's time to FFTL's time; summaries are
the median and the geometric mean of the ratios over a case set and the fraction of cases in
which FFTL is faster than the fastest other library on that platform (ratio above 1); a ratio close to 1 is to be read against the A/A band of the machine. Every
number in the paper is generated by a script in the paper repository from the result files.

\subsection*{Transcript and cost analysis}
The process record consists of the Claude Code transcripts of the FFTL workspace with time stamps
of every message and tool call, archived append-only after the working sessions, the unrewritten Git
histories of FFTL.jl and of the workspace, and the dated workspace notes (decision log, ledger of
gaps, provenance notes). The transcripts are not published: they contain the author's working
conversation, personal remarks and access tokens. What this paper reports from them is derived by
scripts in the paper repository, which are published together with their outputs (codes, counts,
time stamps without text).

Up to the public release, the record holds \val{proc_sessions} Claude Code sessions with
\val{proc_user_messages} messages of the author (counted with records that continued sessions
repeat; the coding corpus below, selected by its own script, holds \val{fig3_messages_corpus} of
them, and the first coder coded \val{fig3_messages}) and \val{proc_tool_calls} tool calls of the agent,
\val{proc_oc_sessions_interactive} sessions in which the author worked through opencode with
open-weight models on academic servers (\val{proc_oc_user_messages} messages), and
\val{proc_oc_sessions_run} opencode runs that the Claude Code session started for delegated tasks
(\texttt{scripts/procstats.py}). Wall-clock time runs from the first to the last event
(\val{proc_wall_hours} hours). Active time is the sum of the intervals between consecutive events of
all these sessions less than 15 minutes apart (\val{proc_active_hours} hours, of which
\val{proc_active_hours_claude} hours with events of the Claude Code sessions alone); agents work on
alone during many of these intervals, so this is an upper bound on the author's working time, not a
measure of it. Tool calls, Fig.~\ref{fig:anatomy}a,b and the coding below cover the Claude Code
sessions.

Token counts per model are summed from the usage records of the transcripts, subagents included:
the development agent (Claude Opus 5.5) produced \val{cost_opus_share} of the model responses,
smaller models of the same family the rest. Priced at Anthropic's API list prices of November 2026,
the use up to the release would have cost \val{cost_total_usd} US dollars, about
\val{cost_per_active_hour_usd} dollars per active hour; the range comes from cache writes, whose
lifetime and hence price the transcripts do not record (\texttt{scripts/methodvalues.py}). Most of
the cost is reading the cached context of long sessions, not generating code. The author worked
under a flat-rate subscription, so the list price states what the same use would cost through the
API, not what was paid. The language models used to code the messages (below) and the similarity
analysis are not included.

\paragraph{Coding of the author's messages.}
The unit of analysis is one message of the author to a Claude Code session of the FFTL workspace
or of this paper's repository (\val{cod_messages} messages from \val{cod_first_day} to \val{cod_last_day};
\texttt{scripts/messages.py}). Each message was coded on three dimensions by a codebook written
before the coding (Supplementary Section~S6): its function (goal,
standard of comparison, rule, correction, inspection, decision, information, coordination,
approval, or outside the library), its initiative (the author raises the topic, responds to the
agent, or passes on something from outside) and its subject (performance, correctness, coverage,
code, process, documentation). Two language models coded every message independently, one message
at a time with the agent's preceding text: an open-weight model on an academic cloud (GLM-5.3
Flash, temperature 0, \texttt{scripts/codemsgs.py}) and Claude Haiku, a smaller model of the
same family as the development agent; no human coder was involved. On
the primary function the two agreed in \val{agr_same_A} of the \val{agr_n} messages that both
coded (Extended Data
Table~\ref{tab:agreement}), Cohen's
$\kappa$ \val{agr_kappa_A}; on the subjects $\kappa$ was \val{agr_kappa_C_range}. On initiative
they agreed poorly ($\kappa$ \val{agr_kappa_B}), so no result in this paper rests on that
dimension. Results are reported only where both codings agree in substance, with both values.

\paragraph{Gap episodes.}
For every gap in the ledger with a recorded start of work, the record from two hours before that
start to fifteen minutes after it (the author's messages, briefs from other sessions and the
agent's texts that name the gap or its case) was coded for who started the work: the agent
unprompted, the author, a work order from another session, or outside developers
(\texttt{scripts/episodes.py}). The two coders agreed on \val{agr_ep_same} of \val{agr_ep_n}
episodes that both coded. The short window misses earlier decisions, and many restarts follow a
generic request rather than one naming the gap; the episodes are therefore used as documented
examples, not counted.

\paragraph{The live Julia session.}
The agent evaluated Julia code in two ways: in a running Julia session through an MCP server
(Kaimon\cite{burke2026kaimon}), which keeps compiled code in memory and reloads edited package code with
Revise, and in fresh Julia processes started from the shell, locally or on the remote machines.
From \val{repl_first_day} to \val{repl_last_day} the transcripts of the FFTL workspace contain
\val{repl_session_evals} evaluations in the session and \val{repl_shell_julia} local and
\val{repl_ssh_julia} remote Julia processes. An evaluation in the session returned after a median
of \val{repl_session_median} (90th percentile \val{repl_session_p90}), a Julia process after
\val{repl_shell_median} (\val{repl_shell_p90}); the processes include long benchmark runs, so the
two are not directly comparable. The agent used the session to try algorithms before they went
into the package (\val{repl_kind_defines} evaluations define functions), to check accuracy against
FFTW (\val{repl_kind_accuracy}), to time code (\val{repl_kind_timing}), to load competitors and GPU
backends (\val{repl_kind_competitor}) and to inspect the compiled code for type instabilities and
allocations (\val{repl_kind_inspect}); one evaluation can fall into several groups.
\val{repl_first_two_days_share} of the session evaluations fall on the first two days. The session
was not always available: on \val{repl_outage_days} of \val{repl_days} days it was disconnected or
unreachable (\val{repl_outage_dates}), and it was restarted \val{repl_restarts} times,
\val{repl_restarts_failure} times after a failure and \val{repl_restarts_revise} times because Revise
cannot reload changed type definitions or generated functions. On days without the session the
agent worked with fresh processes only. Evaluation kinds and restart reasons are classified by
regular expressions on the code and the surrounding text and are approximate
(\texttt{scripts/replstats.py}). The opencode sessions on the remote machines, which also used
Kaimon, are not included.

\subsection*{Use of language models in preparing this paper}
Beyond the development itself, language models were used in three places, each described where it
occurs: the coding of the author's messages (above), the similarity analysis (below) and the
manuscript. The manuscript text, the analysis scripts and the figure scripts were drafted by
Claude Code with the same model as the development agent, at the author's direction and in
sessions that belong to the archived record. The author set the questions, the structure and the
claims, revised the text and checked each statement against the record; every number in the text
is written by a script from the archived data (Data availability), not typed in. The author is
accountable for the content.

\subsection*{Similarity analysis}
The model that wrote FFTL has very likely seen FFTW's source during training. To test whether FFTL
reproduces it, an agent kept apart from the development read FFTW \val{sim_fftw_version} (source
archive checked against the published checksum; the benchmarks use version 3.3.11) and compared it with FFTL at the public release
(\texttt{\val{sim_fftl_release}}) and at the version measured here (v0.2.0, \texttt{\val{sim_fftl_current}}). Nothing from FFTW's source returned to the development or to
this paper: the analysis reports FFTW only through its papers\cite{frigo1998fftw,frigo2005fftw3}
and manual, and its notes on FFTW's internals are kept outside the repositories
(\texttt{scripts/similarity/}).

The analysis had four parts. First, the architecture: of \val{sim_arch_elements} elements of FFTL
(plan structure, decomposition, kernel generation, real and real-to-real transforms, buffering,
threading, SIMD, the C library), \val{sim_arch_papers} are as described in FFTW's papers or
manual, \val{sim_arch_textbook} are textbook techniques, \val{sim_arch_different} depart from
FFTW's published design and \val{sim_arch_own} are FFTL's own. The core differs: FFTL builds its
plans by a fixed rule instead of a measuring planner, chains self-sorting (Stockham) passes instead
of recursive plans, generates kernels without FFTW's simplifier and scheduler, and computes real
transforms through complex transforms of half the length. Second, a test for memorised code: from
FFTW's source the agent listed \val{sim_src_details} details that are not in FFTW's papers or
manual and are not textbook material (planner heuristics, solver rules, thresholds, buffering,
real-transform and generator details). Such a detail in FFTL could not have come from the
literature. In the measured version \val{sim_src_current_present} are present,
\val{sim_src_current_partly} partly and \val{sim_src_current_absent} absent
(\val{sim_src_release_present}, \val{sim_src_release_partly} and \val{sim_src_release_absent} at
the release); none of the \val{sim_src_planner_n} planner details, \val{sim_src_real_n}
real-transform details and \val{sim_src_generator_n} generator rules is present, and each of the
\val{sim_src_independent_source} present or partial ones (instruction idioms, table and cache
conventions) has an independent public source. Third, literal checks, calibrated on pairs of
libraries known to be independent: token fingerprints (winnowing over normalised sequences of
\val{sim_fp_k} tokens) cover \val{sim_fp_share} of FFTL's Julia code against FFTW, below the
\val{sim_fp_control_share_range} of the control pairs, with a longest common run of
\val{sim_fp_longest} tokens (controls \val{sim_fp_control_longest_range}); none of
\val{sim_comment_blocks} comment and string blocks shares a sequence of \val{sim_comment_n} words
with FFTW; FFTL contains no floating-point literal of four or more digits and computes its
constants. FFTL's FFTW-compatible C header matches FFTW's in names and signatures, as compatibility
requires; where FFTW's header and manual name parameters differently, it follows the manual in
\val{sim_hdr_follows_manual} of \val{sim_hdr_differ} functions, and none of the
\val{sim_hdr_undocumented_macros} undocumented flag macros of FFTW's header appears in it. Fourth,
the permissively licensed ducc0 and pocketfft, which could be read during development: FFTL shares
\val{sim_ducc_shared} elements with them, \val{sim_ducc_distinctive} of them specific design choices.
For three of the four the transcripts record no reading of the corresponding code before FFTL's
commit; for the fourth, lane buffers, a session of the NFFT.jl work had seen two lines of it a day
earlier, with no trace in the FFTL sessions. All are credited as the same ideas, found
independently (Supplementary Section~S4). One trace of training knowledge was found: the name of an FFTW function that is
exported by FFTW's library but not described in its manual entered a work brief for the C
interface without any earlier source in the record; it appears in a comment of FFTL's header, not
in its code (\texttt{libfftl/include/fftw3.h}).

A second reading repeated the test for memorised code with a model of another family, the
open-weight \val{sim2_model} on an academic cloud (through opencode), working alone in a directory
that held FFTW's source, papers and manual and the two FFTL states, without the first reading's
verdicts. It listed \val{sim2_details} source-only details of its own, \val{sim2_also_in_first} of
which describe a detail of the first list. In the measured version \val{sim2_current_present} of
them are present, \val{sim2_current_partly} partly and \val{sim2_current_absent} absent
(\val{sim2_release_present}, \val{sim2_release_partly} and \val{sim2_release_absent} at the
release). The present ones are real-transform techniques for which the reader itself names a
textbook source (a real transform as a complex transform of half the length, real values at zero
and Nyquist frequency, the sine transform by odd extension), so they do not belong on such a list;
none of its planner details is present. Judging the first list anew, it agreed with the first
reading on \val{sim2_agree_current} of the \val{sim_src_details} details in the measured version
(Cohen's $\kappa$ \val{sim2_kappa_current}) and on whether a detail is absent in
\val{sim2_agree_absent_current}. It judged \val{sim2_rej_current_present} present (first
reading \val{sim_src_current_present}), among them the symmetric butterfly of the odd-prime
kernels, a textbook technique, and none of the planner details present or partly
(\texttt{scripts/similarity/summarise.py}).

The first analysing agent belongs to the same model family as the development agent; the second
reading removes this limit for the test for memorised code but not for the other three parts, and
neither reading was made by a person. Token comparison across languages is weak; the controls make
the numbers comparable, not sensitive.

\subsection*{Data availability}
The raw benchmark results of the measurement campaign and of Fig.~\ref{fig:trajectory}, the
ledgers of gaps and regressions and the data derived from them are available at Zenodo under
\href{https://doi.org/10.5281/zenodo.24697573}{\nolinkurl{doi:10.5281/zenodo.24697573}}\cite{knopp2026fftldata}. The data package also holds the data derived from the process
record, without message text: the codes of the author's messages with their time stamps, the
episode codes and the process counts. The agent transcripts are not public, because they contain
personal conversation.

\subsection*{Code availability}
FFTL.jl is available under the MIT licence at \url{https://github.com/JuliaMath/FFTL.jl}; the version
measured here is v0.2.0 (commit \texttt{1efbaf1}), archived at Zenodo under
\href{https://doi.org/10.5281/zenodo.24430375}{\nolinkurl{doi:10.5281/zenodo.24430375}}\cite{knopp2026fftl} (all versions:
\href{https://doi.org/10.5281/zenodo.24430374}{\nolinkurl{doi:10.5281/zenodo.24430374}}). The C library libfftl is part of the same repository. The scripts that compute every figure, table
and number of this paper from the data are part of the data package\cite{knopp2026fftldata} (MIT licence).

\section*{Extended Data}

\begin{table}[H]
  \centering
  \small
  \input{tables/ed-h2h}
  \par\medskip
  \begin{minipage}{\textwidth}\small
  \refstepcounter{edtable}\label{tab:h2h}\textbf{Extended Data Table \theedtable{} \textbar{} FFTL against each library.} For every panel of
  Fig.~\ref{fig:speedup} and every competitor on its own: the cases both compute, the share of
  them in which FFTL is faster, and the median and geometric mean of the speed-up (the
  competitor's time divided by FFTL's); last column: share of cases in which FFTL reaches at least
  80\,\% of the competitor's speed. The graphics processors are also split by precision (F32,
  F64; ``both'' combines them); FFTW planned in MEASURE mode; thr., threads. Same runs as
  Fig.~\ref{fig:speedup} (\texttt{scripts/headtohead.py}).
  \end{minipage}
\end{table}

\begin{table}[H]
  \centering
  \small
  \input{tables/ed-families}
  \par\medskip
  \begin{minipage}{\textwidth}\small
  \refstepcounter{edtable}\label{tab:families}\textbf{Extended Data Table \theedtable{} \textbar{} FFTL by case family and transform kind.} For every
  panel of Fig.~\ref{fig:speedup} and the 32-thread run on the EPYC: the cases of each family
  (tuned: sizes the heuristics were tuned on; held-out: sizes drawn after development and never
  used for tuning; non-smooth: lengths with a prime factor above 31) and of each kind group, the
  share in which FFTL is faster than the fastest other library, and the median speed-up. The M1
  Max GPU computes single precision only. Same runs as Fig.~\ref{fig:speedup}
  (\texttt{scripts/fig1.jl}, \texttt{scripts/edtables.py}).
  \end{minipage}
\end{table}

\begin{table}[H]
  \centering
  \small
  \input{tables/ed-agreement}
  \par\medskip
  \begin{minipage}{\textwidth}\small
  \refstepcounter{edtable}\label{tab:agreement}\textbf{Extended Data Table \theedtable{} \textbar{} Agreement of the two coders, function by function.}
  Messages of the author that each coder (coder 1: GLM-5.3 Flash; coder 2: Claude Haiku) gave
  the primary function, messages both gave it, and Cohen's $\kappa$ of that function against all
  others. Agreement is low for standard of comparison, rule and decision; the text reports both
  codings and claims no more than they share (Methods; \texttt{scripts/edtables.py}).
  \end{minipage}
\end{table}

\section*{Acknowledgements}
The author thanks Niklas Hackelberg (Fraunhofer IMTE) for many hints and valuable discussions
while this project took shape, among them the observation that some vendor GPU libraries offer no
real-to-real transforms, for equipping one of the author's projects with JuliaC, which showed how
Julia code becomes a compiled C library, and for introducing the author to agentic software development.

\section*{Competing interests}
The author declares no competing interests.

\clearpage
\setcounter{section}{0}\setcounter{figure}{0}\setcounter{table}{0}
\renewcommand{\thefigure}{S\arabic{figure}}
\renewcommand{\thetable}{S\arabic{table}}
\renewcommand{\thesection}{S\arabic{section}}
\begin{center}\Large\textbf{Supplementary Information}\end{center}

\nolinenumbers

\section{Implementation}\label{sec:implementation}

This section describes FFTL.jl v0.2.0 (commit \texttt{1efbaf1}).

\subsection*{Algorithms}

FFTL computes the discrete Fourier transform
\begin{equation*}
  X_k = \sum_{j=0}^{n-1} x_j\, \mathrm{e}^{2\pi \mathrm{i}\sigma jk/n}, \qquad k = 0,\dots,n-1,
\end{equation*}
with $\sigma=-1$ for the forward and $\sigma=+1$ for the unnormalised backward transform, in
single and double precision, along any subset of the dimensions of an array. Its functions carry
FFTW.jl's names, so that \texttt{using FFTL} can replace \texttt{using FFTW}.

\paragraph{Stockham chains.}
A length $n = R_1 R_2\cdots R_K$ is computed by a chain of $K$ radix stages in the Stockham
(autosort) formulation\cite{cochran1967,vanloan1992}, which needs no bit-reversal permutation
because every stage writes its output in an order that the next stage reads contiguously. Let
$L$ be the length still to be transformed before a stage of radix $R$, $m = L/R$ and $s = n/L$
the number of interleaved subsequences. The stage reads $a_j = x[q + s(p + jm)]$ for
$j = 0,\dots,R-1$ and writes
\begin{equation*}
  y[q + s(Rp + k)] = w^{kp} \sum_{j=0}^{R-1} a_j\, \mathrm{e}^{2\pi\mathrm{i}\sigma jk/R}, \qquad
  w = \mathrm{e}^{2\pi\mathrm{i}\sigma/L},
\end{equation*}
for $p < m$ and $q < s$. The inner index $q$ runs over contiguous memory, which is where the
kernels vectorise. The same formula covers a batch: a transform along a dimension with stride
$S$ is the chain started with $s = S$, so the $S$ lanes become part of $q$ and no transposition
is needed for multidimensional arrays. The stages alternate between the output array and one work
buffer such that the last stage writes the output. Twiddle tables are computed in double
precision from evaluations of $\exp(\mathrm{i}\pi t)$ on the first octant (when 8 divides $n$);
the rest of the unit circle follows exactly from its symmetries.

\paragraph{Radices and large prime factors.}
Every prime up to 73 is a radix: 2 to 16 have straight-line codelets, and the primes from 17 to
73 share one looped kernel (Code generation, below). Lengths whose prime factors are all at
most 73 are computed by a single chain.
The part of a length made of larger primes goes to Bluestein's algorithm\cite{bluestein1970}:
with the chirp $c_j = \exp(\mathrm{i}\pi\sigma j^2/n)$ the identity
$jk = \tfrac12(j^2 + k^2 - (k-j)^2)$ turns the DFT into
\begin{equation*}
  X_k = c_k \sum_{j=0}^{n-1} (x_j c_j)\, \overline{c_{k-j}},
\end{equation*}
a convolution that is evaluated cyclically with two chains of a smooth length $M \ge 2n-1$. The
transform of the filter $\overline{c}$ is computed once per plan and cached. On aarch64, $M$ is
the smallest 5-smooth number above the bound; on x86 a cost model fitted to measured chains picks
a 7-smooth length in $[2n-1,\,1.4\,(2n-1)]$.

A length $n = s\,q$ whose large prime factors make up $q$ and whose small ones make up $s > 1$
needs no convolution of length $2n$. One Cooley--Tukey step with
$j = j_2 + q\,j_1$ and $k = k_1 + s\,k_2$ gives
\begin{equation*}
  X_{k_1 + s k_2} = \sum_{j_2=0}^{q-1} \mathrm{e}^{2\pi\mathrm{i}\sigma j_2 k_2/q}\,
  \mathrm{e}^{2\pi\mathrm{i}\sigma j_2 k_1/n} \sum_{j_1=0}^{s-1} x_{j_2 + q j_1}\,
  \mathrm{e}^{2\pi\mathrm{i}\sigma j_1 k_1/s},
\end{equation*}
that is, a chain of length $s$ over $q$ interleaved lines, twiddles folded into the first chirp
product, and $s$ Bluestein transforms of length $q$. The arithmetic is about that of one Bluestein
transform of length $n$, but a convolution of length about $2q$ fits in cache where one of length
$2n$ often does not. A leftover $q$ stays one Bluestein transform while its convolution takes at
most 4\,MiB; above that, $q$ becomes the full power of its largest prime and $s$ is split again.

\paragraph{Memory traffic and threads.}
Each Stockham stage is one pass over its data, which for transforms larger than the caches
costs one round trip to memory per stage; with several threads memory bandwidth then limits the
transform. FFTL avoids this in three ways. First, a dimension with many lanes (stride $S \ge 16$)
is processed in lane blocks: a block of lanes is read into a buffer sized for the L2 cache, all
stages run there, and the last stage writes back, so the dimension costs one read and one write
of memory. Threads take blocks from a shared atomic counter, four blocks per thread, so a slow
core delays the pass by one block. Second, when a plane of dimensions 1 and 2 fits in $2^{17}$
complex values, both dimensions are transformed plane by plane while the plane is in cache.
Third, a single long contiguous line on several threads ($n \ge 2^{13}$) uses the four-step
algorithm\cite{bailey1990} with $n = n_1 n_2$ and $n_1$ close to $\sqrt{n}$: DFTs of length $n_2$
in a cache buffer, multiplication by $\exp(2\pi\mathrm{i}\sigma j_1 k_2/n)$ and a transposed
write, followed by DFTs of length $n_1$ that write the output in natural order, each step reading
and writing memory once. Lengths with large prime factors and long real lines are threaded in the
same way, and on x86 large Bluestein convolutions run as a four-step transform on one thread.
Cache sizes are queried when the package loads and can be overridden.

\paragraph{Real and real-to-real transforms.}
A real line of even length $n = 2M$ is read in place as $M$ complex values
$z_j = x_{2j} + \mathrm{i}x_{2j+1}$, transformed by a complex chain of length $M$, and split into
the even and odd parts of the spectrum\cite{sorensen1987}. Since $w^{M-k} = -\overline{w^k}$, the
pair $k, M-k$ shares one complex product; the inverse (c2r) runs the same steps backwards. Odd
lengths use a complex transform of length $n$. FFTL implements the eleven real-to-real kinds of
FFTW's documented interface, with FFTW's definitions and names: DCT-I to IV, DST-I to IV, the
discrete Hartley transform and the halfcomplex pair R2HC and HC2R. Each is reduced to a real or
complex DFT with pre- and post-twiddles: DCT-II by the reordering of Makhoul\cite{makhoul1980},
DCT-III as its transpose, DCT-IV for even $n$ through a complex DFT of length $n/2$, DCT-I and
DST-I from a real DFT of the even or odd extension of length $2(n \mp 1)$, and the DST kinds from
the DCT kinds by sign changes and reversal. The reductions were derived from the definitions and
are checked against them in the tests.

\paragraph{Other floating-point types.}
Element types beyond Float32 and Float64 (BigFloat, Double64, Float128) use a generic path
without SIMD: a recursive mixed-radix FFT with twiddles computed in the element type and
Bluestein's algorithm for prime factors above 31. It serves as a high-precision reference.

\subsection*{Code generation and planning}

\paragraph{Codelets from a symbolic generator.}
FFTL contains no hand-written codelets and ships no generated source. A generator of
\val{tl_codegen_lines} lines of Julia produces the straight-line code of a size-$R$ DFT for $R \le 16$.
Composite radices $R = r_1 r_2$ are split in registers. Odd primes use the symmetric form
$X_k, X_{R-k} = A \pm \sigma\mathrm{i}B$, where $A$ collects $a_j + a_{R-j}$ with cosines and
$B$ collects $a_j - a_{R-j}$ with sines, which halves the multiplications. Every term carries a
pending rotation $(-\mathrm{i})^k$: a multiplication by $\pm\mathrm{i}$ or $-1$ is not executed
but recorded, and folded into the addition that consumes the term, which then becomes a plain
addition, a subtraction or a complex add-with-rotation. When the package is compiled, the
generated code defines one plain method per stage kernel, radix, sign and vector type; unlike
\texttt{@generated} functions, plain methods leave no optimised intermediate code in the package
image. FFTW also generates its codelets, with a separate OCaml program, genfft, that simplifies a
DAG and schedules it\cite{frigo1999genfft}; FFTL's generator runs inside the package and leaves
scheduling and register allocation to LLVM.

\paragraph{Looped kernel for the primes 17 to 73.}
Straight-line code for a prime radix $R$ has about $R^2/2$ statements with as many constants,
which no longer fit in registers. The primes from 17 to 73 therefore share one stage kernel that
takes the radix and a table of cosines and sines as arguments and evaluates the symmetric form as
loops, up to eight output pairs per pass over the inputs. A further prime costs a table, not
code; the limit of 73 was set by measurement against Bluestein's algorithm. The kernel was contributed after the release by an outside developer, as
a pull request reviewed and merged by the author (Supplementary Table~\ref{tab:timeline}).

\paragraph{Complex values in registers.}
Kernels keep complex numbers interleaved in SIMD registers and use the complex instructions of
each platform (FCADD and FCMLA on ARMv8.3 and later, \texttt{vaddsubpd} and
\texttt{vfmaddsubpd} on x86). Each stage takes the widest vector type, from 512 bit down to one
complex value, whose number of complex values divides its stride.

\paragraph{Planning without measurement.}
FFTW chooses among many algorithms by timing them (MEASURE, PATIENT) or by a cost estimate
(ESTIMATE), and can store the result as wisdom\cite{frigo2005fftw3}. FFTL has no measuring
planner. Instead, a fixed heuristic chooses the radix sequence. A brute-force search over all radix
sequences of up to five stages on the M1 Max put it within \val{heuristic_bruteforce_gap_pct} of
the best sequence on average (v0.2.0); a planner that times radix sequences could gain no more
than this on the lengths searched.
The heuristic works on the prime factorisation: radix 4 for powers of two, radix 8 where 32
vector registers allow it (NEON, AVX-512), merged radices 12, 6 and 10 on aarch64 and for
batches, and every other prime as a radix of its own. For strided passes it checks the cache: a
radix-$R$ stage reads $R$ streams that are $S n/R$ elements apart, and when that spacing is a
multiple of the L1 set stride, more than eight streams share a set and evict each other. Above
stride 256 no radix exceeds 8, and a sequence that would still conflict is replaced by the prime
factors packed into radices of at most 8.

\paragraph{One chain form and plan cost.}
Every smooth length runs on one chain type whose radix sequence and stage records are data, so
nothing is compiled when a plan of a new length is made; the run-time plan's type depends on the
element type only, which the C library needs (below).
Tables are cached across plans, so a second plan of the same size costs a lookup:
\val{plan_second_m1} for \val{plan_second_case} on the M1 Max, against
\val{plan_fftw_measure_m1} for an FFTW plan of that size in MEASURE mode without wisdom (v0.2.0,
native FFTW). The first plan in a fresh process, a complex transform of length 1024 including its
first execution, took \val{plan_first_m1}.
Execution of all plans is type-stable and, after one warm-up call, free of allocations; the test
suite checks this with Julia's inference tests.

\subsection*{Pass interface}

The FFT inside an NFFT, and in many other grid methods, is not a plain transform of a whole
array: it is a sequence of batched one-dimensional transforms along single dimensions of
sub-arrays. FFTL exposes this operation directly. \texttt{plan\_pass(v, d)} plans the DFT along
dimension $d$ of all lines of a strided view $v$, in place or out of place, with the lane blocks
and the four-step algorithm described above; real (r2c, c2r) and real-to-real passes are planned
the same way. Variants whose kernels are chosen at run time let a program keep passes of many
lengths in one container and still be compiled ahead of time. A pass transforms every line in
full. Masks that skip zero inputs or unneeded outputs would act only on the first or last of the
$K$ stages, so for a nonzero fraction $f$ they would save at most about $(1-f)/K$ of the work.

NFFT.jl\cite{knopp2023nfft} uses this interface as its FFT backend on its main branch: its plans
call one pass plan per box of the oversampled grid and dimension, on their own tasks, and skip
whole boxes of lines instead of masking within a line.

\subsection*{GPU path and C library}

\paragraph{GPU kernels from the same generator.}
The GPU path is a package extension on KernelAbstractions.jl\cite{churavy2026ka}, which compiles
one kernel source for Metal, CUDA, ROCm, oneAPI and the CPU. The codelet generator runs
unchanged on scalar complex values, and the kernels of a plan are generated and compiled when it
is made.
A transform is a short chain of global Stockham passes with large radices (up to 4096). Each pass
is one kernel launch whose workgroup transforms $G$ adjacent lanes: it keeps the $G R$ values in
workgroup memory and runs a local Stockham chain of codelets on them. Adjacent lanes read
contiguous segments of $G$ elements, and passes whose output stride is 1 transpose through
workgroup memory so that stores are contiguous as well. The twiddle $\exp(2\pi\mathrm{i}\sigma
t/n)$ between passes is the product of three entries of small tables that stay in the L1 cache.
The number and lengths of the passes follow a rule set per device class, measured on an M1 Max
against Apple's MPSGraph FFT (through Metal.jl) and, for all other backends, on an NVIDIA RTX
A6000 against cuFFT. On CUDA, passes are launched as plain CUDA.jl kernels with parameter blocks
built at plan time and may use dynamic shared memory beyond the static 48\,KB.

\paragraph{Large prime factors on the GPU.}
The GPU codelets stop at 31. A dimension of prime length $p$ whose $p-1$ has no prime factor above
13 and fits one pass runs Rader's algorithm\cite{rader1968prime}: the
DFT becomes a cyclic convolution of length $p-1$, computed in one kernel in workgroup memory with
loads and stores permuted by powers of a generator modulo $p$. Rader's algorithm inside the radix
kernels and the limit of 13 follow the VkFFT paper\cite{tolmachev2023vkfft}; the limit was
confirmed by measurement. Other lengths use Bluestein's algorithm with a convolution length
$M = o\cdot 2^a \ge 2n-1$, $o \in \{1,3,5,7,9,15\}$ (on Apple GPUs a power of two when it fits
one pass). When $M$ fits one pass, the whole convolution runs in one kernel; otherwise the chirp
multiplications are load and store hooks of the first and last pass. The fused kernels split
their length into the fewest radices up to 16, as the VkFFT paper also recommends. They, and on
Apple GPUs also the plain one-pass kernels along strided dimensions, take the lines in memory
order with any number of lines per workgroup, the surplus lanes repeating the last line; this
keeps workgroups full when the line count is prime, as ducc0 does for an incomplete SIMD group on
the CPU\cite{ducc0}.

\paragraph{Real transforms on the GPU.}
The GPU path covers complex, real and all real-to-real transforms. Even real lengths run a
complex transform of half the length with the pre- and post-processing inside its first and last
pass; odd lengths pack two real lines into one complex line of length $n$. The real-to-real kinds
are reduced to complex DFTs in the same way. Because small transforms are bound by the host's
launch rate, a real transform along the first dimension runs in one launch wherever its complex
DFT is one kernel.

\paragraph{C library.}
libfftl compiles FFTL into a shared library whose interface is FFTW3's: the C functions in both
precisions, the legacy Fortran routines and the Fortran 2003 interface, with the basic, advanced
and guru planners, all eleven real-to-real kinds, any rank and every layout of the FFTW manual.
The header files were written from the manual; no FFTW header or source file was read. A program
written for FFTW compiles against libfftl unchanged, and one already linked against FFTW's shared
library can load libfftl in its place. Layouts that are not one dense array are copied through a
buffer of the plan; planner flags change nothing, and there is no wisdom. Long-double,
quad-precision and MPI transforms are not provided.
The library is compiled with JuliaC in trimmed mode (\texttt{juliac --trim=safe}), in which a
verifier requires every call reachable from the entry points to be resolved at compile time; the
run-time plans and the fixed set of kernels make this possible. On macOS the library
takes \val{libfftl_lib_size} and the whole bundle with the runtime \val{libfftl_bundle_size}
(v0.2.0).
A transform called from C through the FFTW3 interface took \val{libfftl_exec_ratio} of the time
of the same plan called from Julia (v0.2.0, M1 Max, geometric mean over 14 cases).
The tests, run in continuous integration on Linux and macOS, compare the same C and Fortran
programs linked against FFTW and against libfftl: \val{libfftl_ctest_count} against direct sums
and \val{libfftl_fftw3_compare_count} of the two libraries' outputs, all passed at v0.2.0.

\section{Accuracy}\label{sec:accuracy}
\input{si-accuracy}

\section{Development timeline}\label{sec:timeline}

\subsection*{Origin and the first days}
FFTL grew out of the rework of NFFT.jl\cite{knopp2023nfft}, the author's library for the
non-equispaced fast Fourier transform, with the same coding agent. The remaining gaps of NFFT.jl
lay in cases where ducc0\cite{ducc0} could rely on its own FFT, while NFFT.jl called FFTW as a
closed component. That rework is merged into the main branch of NFFT.jl
(\url{https://github.com/JuliaMath/NFFT.jl}) but not yet released.

The author's opening instructions were three: the code is MIT-licensed, no GPL-licensed source
may be read, and the goal is to be faster than FFTW. The agent was allowed to read
FFTA.jl\cite{ffta}, an MIT-licensed pure-Julia FFT, as a starting point. It first benchmarked
FFTW, ducc0, FFTA.jl and Apple's vDSP on the author's machine, found FFTA.jl several times slower
than FFTW and built for generic number types rather than speed, and proposed a new package
instead of extending it. It then wrote prototypes of the transform kernels. \val{evt_go_to_first_faster_min}
minutes after the author's go-ahead, and \val{evt_start_to_first_faster_min} minutes after the
session had started, the agent reported the first measurement in which its prototype was faster
than FFTW with planning in MEASURE mode, for double precision on one thread at every power of two
from \val{evt_first_faster_from} to \val{evt_first_faster_to}. This measurement was taken
on a loaded machine with the best factorisation found by exhaustive search; it showed that the
target was within reach, not that it was met.

The architecture came from the agent. In its first plan, before any code was written, it
proposed Stockham-type chains of passes\cite{cochran1967,vanloan1992} with kernels generated for
each radix, and it kept this design throughout. The author decided what to cover next, the agent
how. The first evening produced the complex transform for powers of two, generated kernels for
all primes up to 31, Bluestein's algorithm\cite{bluestein1970} for larger prime factors,
multidimensional transforms and threads. On the second day followed batched passes along one
dimension, the real-input and real-to-real transforms, and, at the author's request,
the graphics processors. Because the author works on a Mac, the GPU path was first written for
Apple's Metal and only then tuned for NVIDIA hardware; both use the same kernels through
KernelAbstractions.jl\cite{churavy2026ka}. Supplementary Table~\ref{tab:timeline} lists the
milestones up to the version measured in this paper.

\begin{table}[ht]
  \centering\small
  \input{tables/si-timeline}
  \caption{Milestones of FFTL's development: for each, the first commit that introduced it, by
  author time (Central European Time). From the Git history of FFTL.jl up to v0.2.0
  (\texttt{scripts/timeline.py}).}
  \label{tab:timeline}
\end{table}

\subsection*{Before and after the release}
The development falls into two phases. In the first, the author and the coding agents worked
alone: \val{ph_p1_commits} commits over \val{ph_p1_days} days, in a repository that was private
until the package was submitted to Julia's General registry on \val{ph_release_date}. In the
second, the package was public. In the \val{ph_p2_days} days up to \val{ph_p2_end}, the author
and the agents added \val{ph_p2_commits_own} commits in \val{ph_own_prs} pull requests;
\val{ph_ext_people} outside developers contributed \val{ph_ext_prs} pull requests with
\val{ph_p2_commits_ext} commits. The first of them was opened \val{ph_first_ext_hours} hours after
the submission to the registry. The second phase shows what the first could not: which weaknesses the author's
choice of benchmarks and machines had hidden.

Two such weaknesses came to light within a day (main text). The first concerned lengths that
combine a smooth part with a prime factor above 31, which FFTL then computed by Bluestein's
algorithm over the whole length. The fix of the same day splits off the smooth part
(Section~\ref{sec:implementation}); besides the one-thread result of the main text, it raised
FFTL with sixteen threads from \val{ph_ns_t16_fftl_before} to \val{ph_ns_t16_fftl_after} of the
speed of the fastest other library on the same \val{ph_ns_lengths} lengths. The blind spot had a
simple cause: the benchmark set contained powers of two, smooth lengths and
\val{cat1_prime_lengths} primes above 31, but no length of the mixed kind. Since FFTW was faster
than FFTL on \val{ph_ns_t1_fftw_beats_fftl_before} of these lengths, the gap would have shown
against FFTW had any been measured.

The second weakness was a missing code path. Neither of the author's x86 machines supports the
512-bit vector instructions (AVX-512), so the first phase generated and tuned kernels for 256-bit
vectors only. The AVX-512 path, contributed by a developer with such hardware, was at
\val{ph_ext_largest_add} added lines the largest outside contribution. The others were smaller
(at most \val{ph_ext_others_add_max} lines): the looped kernel for the primes 17 to 73, radix 16,
one chain form for all smooth lengths, support for strided arrays, threads for lines with a large
prime factor, reuse of buffers and corrections to the documentation.

Between the release and the version measured here (v0.2.0), the author and the agents continued
in the same way. They shrank the precompiled package image, gave real transforms
of lines with a large prime factor their own threads, closed the two largest GPU gaps against
VkFFT (lengths with large prime factors and short real transforms, Main-text Fig.~4) and built
the benchmark harness, with sizes drawn after the release, that produced the figures of this paper.
Masks that pruned passes within a line, added in the first phase, were removed again, because
NFFT.jl, their intended user, skips whole boxes of lines instead (Pass interface, above).

\section{Provenance of the techniques}\label{sec:provenance}

FFTL's algorithms are textbook material; Supplementary Table~\ref{tab:provenance} lists where the
less common techniques come from. FFTW's source, KFR and the GPL parts of ducc0 were never read
during development, and VkFFT only through its paper and documentation. Where FFTL shares a
technique with the permissively licensed ducc0 and pocketfft, the table says so; the similarity
analysis (Methods) gives the evidence that these elements were found independently.

\begin{table}[ht]
  \centering\small
  \begin{tabular}{p{0.42\textwidth}p{0.5\textwidth}}
    \hline
    Technique & Source \\
    \hline
    Stockham chains, symmetric odd-prime butterflies, four-step algorithm, Bluestein's algorithm,
    real and real-to-real reductions & Literature\cite{cochran1967,vanloan1992,bailey1990,bluestein1970,sorensen1987,makhoul1980} \\
    Codelet generator with pending rotations & The agent; FFTW's genfft\cite{frigo1999genfft} known only from its paper \\
    Smooth part by the chain, Bluestein on the large prime factors & Author and agent after an outside report (Section~\ref{sec:timeline}) \\
    Looped kernel for the primes 17 to 73 & Outside developer, pull request after the release \\
    Complex instructions (FCADD, FCMLA) in register kernels & The agent, from the register count of the radix-16 kernel; RustFFT\cite{rustfft} has the same idea, its code was not read \\
    Rader's algorithm inside the GPU radix kernels; merging small radices in fused GPU kernels & VkFFT paper\cite{tolmachev2023vkfft}, read after FFTL's fused Bluestein kernel \\
    Ragged workgroups (surplus lanes repeat the last line) & The agent; ducc0 does the same on the CPU\cite{ducc0}, found independently \\
    Lane buffers with the lines as fastest index; padding against critical strides; Bluestein as a pass of the mixed-radix plan & The agent; ducc0 and pocketfft have the same ideas\cite{ducc0,pocketfft}, found independently \\
    FFTW3 header files of libfftl & FFTW manual\cite{frigo2005fftw3} and the exported symbols of the FFTW library; one function name from the model's training knowledge \\
    \hline
  \end{tabular}
  \caption{Provenance of the techniques in FFTL v0.2.0. From the provenance notes kept with the
  package during development and the agent transcripts.}
  \label{tab:provenance}
\end{table}

\section{The author's part}\label{sec:steering}

The author's part was not only to set goals but to check claims. On the first evening, after
reading the code, the author asked how a transform of \val{tl_question_src_lines} lines (the source at that
time, commit \texttt{\val{tl_question_commit}}) could be the fastest in the world. The agent narrowed its own claim: one
machine, one thread, complex data, the author's benchmark script. It attributed the short code
to the compiler, which takes over the register allocation and instruction scheduling that FFTW
implements in its own code generator\cite{frigo1999genfft}, and to the compactness of the
mathematics.

Apart from the gap reported from outside after the release (Section~\ref{sec:timeline}), the
gaps were found by the agent's benchmark sweeps, overviews and quick tests; none of the
\val{fig4_found_total} entries of the ledger is recorded as first spotted by the author. The
author contributed in three other ways. First, completeness: the agent tended to finish one part
and move on, for instance building the GPU path for complex transforms without the real-input and
real-to-real variants, and had to be reminded that every transform kind belongs on every
platform. Second, goals the agent would not have set itself: the C library libfftl was the
author's request, drawing on a C library built the same way for NFFT.jl; the agent had noted
early that such a build needs a finite set of kernels known in advance, but did not propose it.
Third, quality standards carried over from the NFFT.jl work: type-inferable code that the Julia
compiler can trim into a standalone library. In the NFFT.jl work the agent had concluded that
such code serves Julia users as well, so that trimmability is a matter of code quality rather
than a concession to a tool. In FFTL the changes made for trimming had mixed effects on planning:
the first plan in a fresh process took \val{trimfix_first_ratio_planfft_m1} (M1) and
\val{trimfix_first_ratio_planfft_epyc} (EPYC) of its previous time, the allocations were
unchanged (ratio \val{trimfix_alloc_ratio_planfft_m1}), and later plans, which take
microseconds to milliseconds, took \val{trimfix_second_ratio_planfft_m1} (M1) and
\val{trimfix_second_ratio_planfft_epyc} (EPYC) of their previous time. The working method, from the measurement loop to the notes that hand over context between
sessions and agents, and the review of the code as a whole were taken over from the NFFT.jl
project.

\section{Coding of the transcripts}\label{sec:coding}
The codebook below is the text given to both coders. For the gap episodes, the coders coded
\emph{started by} from the record of two hours before the start of work to fifteen minutes after
it; the other fields come from the ledger of gaps. A result is reported only where both codings
agree in substance, with both values (Methods). Table~\ref{tab:codes} lists the codes at a
glance.

\begin{table}[ht]
  \centering\small
  \begin{tabular}{@{}llll@{}}
    \hline
    \multicolumn{3}{@{}l}{\textbf{Per message}} & \textbf{Per gap episode} \\
    \cmidrule(r){1-3}\cmidrule(l){4-4}
    \textbf{A function} (up to two) & \textbf{B initiative} & \textbf{C subject} & \textbf{Field} \\
    \hline
    A1 goal        & B1 author   & C1 performance   & measurable from \\
    A2 standard    & B2 response & C2 correctness   & noticed by \\
    A3 rule        & B3 outside  & C3 coverage      & work started \\
    A4 correction  &             & C4 code          & started by \\
    A5 inspection  &             & C5 process       & wait \\
    A6 decision    &             & C6 documentation & outcome \\
    A7 information &             &                  & \\
    A8 coordination&             &                  & \\
    A9 approval    &             &                  & \\
    A10 outside the library & &                     & \\
    \hline
  \end{tabular}
  \caption{The codes of the codebook. A message gets at most two functions, the first in this
  order being its primary function, one initiative and every subject it is about; a message
  coded A10 gets no further codes. Definitions as given to the coders follow below.}
  \label{tab:codes}
\end{table}

\begingroup
\setlist[description]{style=multiline, leftmargin=4cm, labelwidth=3.8cm, labelsep=0.2cm,
  itemsep=1pt, parsep=0pt, font=\normalfont\bfseries}
\input{si-codebook}

\endgroup

\bibliographystyle{unsrtnat}
\bibliography{references}
\end{document}

%% file: preamble.tex
\usepackage[T1]{fontenc}
\usepackage[utf8]{inputenc}
\usepackage{lmodern}
\usepackage[a4paper,margin=2.5cm]{geometry}
\usepackage{setspace}
\usepackage{amsmath,amssymb}
\usepackage{graphicx}
\usepackage{float}

\usepackage{booktabs}
\usepackage{enumitem}
\usepackage{xcolor}
\usepackage[super,sort&compress,comma]{natbib}
\usepackage{lineno}
\usepackage{xurl}
\usepackage[hidelinks]{hyperref}
\graphicspath{{figures/}}
\ifdefined\finalversion\else\linenumbers\fi

\newcounter{edtable}
\ifdefined\finalversion
  \newcommand{\todo}[1]{\PackageWarning{manuscript}{todo left in the final version}}
\else
  \newcommand{\todo}[1]{\textcolor{red}{[#1]}}
\fi

\usepackage{comment}
\ifdefined\finalversion
  \excludecomment{outline}
\else
  
\fi

\input{numbers}

%% file: summary.tex
Coding agents increasingly write scientific software. We asked whether one, guided
by a domain expert, can match the best hand-engineered libraries, and what the expert
contributes. The fast Fourier transform
is a severe test: its reference, FFTW, embodies decades of expert work. Here an
agent built such a library in
\val{proc_active_hours_round} active hours within \val{proc_days} days up to its public release.
One Julia package runs on ARM and x86 processors, Apple and NVIDIA graphics processors and as a C
library. Measured \val{ph_p2_days} days later, it was faster than the fastest other library in \val{fig1_cpu_faster_range} of cases on the
processors and in \val{fig1_m1gpu_faster} on the Apple graphics processor, and on a par with VkFFT
on the NVIDIA graphics processor. The record shows the agent taking up gaps measured against competitors
while the expert mostly checked its work; a few decisions on what to measure against
acted as the specification.

%% file: tables/ed-h2h.tex
\setlength{\tabcolsep}{4pt}
\begin{tabular}{lllrrrrr}
\hline
Platform & Library & Prec. & Cases & Faster & Median & Geo.\ mean & $\ge 0.8$ \\
\hline
M1 Max CPU, 1 thr. & ducc0 & both & 536 & 95\,\% & 2.02 & 1.96 & 99\,\% \\
 & FFTW & both & 682 & 91\,\% & 1.32 & 1.45 & 100\,\% \\
 & vDSP & both & 41 & 73\,\% & 1.17 & 1.07 & 78\,\% \\
M1 Max CPU, 8 thr. & ducc0 & both & 536 & 96\,\% & 2.10 & 2.08 & 99\,\% \\
 & FFTW & both & 682 & 83\,\% & 1.34 & 1.39 & 95\,\% \\
EPYC CPU, 1 thr. & ducc0 & both & 536 & 87\,\% & 1.68 & 1.64 & 95\,\% \\
 & FFTW & both & 682 & 85\,\% & 1.44 & 1.54 & 96\,\% \\
EPYC CPU, 16 thr. & ducc0 & both & 536 & 94\,\% & 1.83 & 1.87 & 99\,\% \\
 & FFTW & both & 682 & 79\,\% & 1.43 & 1.47 & 91\,\% \\
M1 Max GPU & MPSGraph & F32 & 266 & 99\,\% & 2.91 & 2.97 & 100\,\% \\
 & VkFFT & F32 & 337 & 73\,\% & 1.38 & 1.47 & 88\,\% \\
RTX A6000 GPU & cuFFT & both & 532 & 74\,\% & 1.25 & 1.28 & 93\,\% \\
 & cuFFT & F32 & 266 & 64\,\% & 1.07 & 1.15 & 93\,\% \\
 & cuFFT & F64 & 266 & 85\,\% & 1.36 & 1.42 & 93\,\% \\
 & VkFFT & both & 674 & 49\,\% & 0.99 & 1.02 & 79\,\% \\
 & VkFFT & F32 & 337 & 28\,\% & 0.91 & 0.90 & 74\,\% \\
 & VkFFT & F64 & 337 & 69\,\% & 1.20 & 1.15 & 85\,\% \\
\hline
\end{tabular}

%% file: tables/ed-families.tex
\setlength{\tabcolsep}{4pt}
\begin{tabular}{lrrrrrrrrr}
\hline
 & \multicolumn{3}{c}{tuned} & \multicolumn{3}{c}{held-out} & \multicolumn{3}{c}{non-smooth} \\
Panel & Cases & Faster & Median & Cases & Faster & Median & Cases & Faster & Median \\
\hline
M1 Max CPU, 1 thr. & 386 & 82\,\% & 1.21 & 184 & 89\,\% & 1.49 & 112 & 87\,\% & 1.21 \\
M1 Max CPU, 8 thr. & 386 & 86\,\% & 1.27 & 184 & 82\,\% & 1.43 & 112 & 64\,\% & 1.15 \\
EPYC CPU, 1 thr. & 386 & 77\,\% & 1.22 & 184 & 76\,\% & 1.39 & 112 & 75\,\% & 1.21 \\
EPYC CPU, 16 thr. & 386 & 74\,\% & 1.24 & 184 & 83\,\% & 1.38 & 112 & 71\,\% & 1.29 \\
EPYC CPU, 32 thr. & 386 & 69\,\% & 1.21 & 184 & 81\,\% & 1.33 & 112 & 71\,\% & 1.29 \\
M1 Max GPU & 189 & 80\,\% & 1.44 & 92 & 63\,\% & 1.20 & 56 & 64\,\% & 1.26 \\
RTX A6000 GPU & 378 & 49\,\% & 1.00 & 184 & 34\,\% & 0.91 & 112 & 49\,\% & 0.99 \\
\hline
 & \multicolumn{3}{c}{c2c} & \multicolumn{3}{c}{r2c/c2r} & \multicolumn{3}{c}{r2r} \\
Panel & Cases & Faster & Median & Cases & Faster & Median & Cases & Faster & Median \\
\hline
M1 Max CPU, 1 thr. & 224 & 81\,\% & 1.20 & 308 & 85\,\% & 1.23 & 150 & 90\,\% & 1.63 \\
M1 Max CPU, 8 thr. & 224 & 79\,\% & 1.15 & 308 & 84\,\% & 1.30 & 150 & 81\,\% & 1.63 \\
EPYC CPU, 1 thr. & 224 & 67\,\% & 1.17 & 308 & 73\,\% & 1.16 & 150 & 98\,\% & 2.03 \\
EPYC CPU, 16 thr. & 224 & 64\,\% & 1.15 & 308 & 77\,\% & 1.23 & 150 & 91\,\% & 1.77 \\
EPYC CPU, 32 thr. & 224 & 59\,\% & 1.10 & 308 & 74\,\% & 1.22 & 150 & 89\,\% & 1.75 \\
M1 Max GPU & 112 & 82\,\% & 1.38 & 154 & 70\,\% & 1.31 & 71 & 63\,\% & 1.38 \\
RTX A6000 GPU & 224 & 50\,\% & 1.01 & 308 & 41\,\% & 0.96 & 142 & 46\,\% & 0.97 \\
\hline
\end{tabular}

%% file: tables/ed-agreement.tex
\begin{tabular}{lrrrr}
\hline
Function & Coder 1 & Coder 2 & Both & $\kappa$ \\
\hline
goal & 113 & 96 & 70 & 0.62 \\
standard of comparison & 16 & 7 & 4 & 0.34 \\
rule & 29 & 59 & 17 & 0.35 \\
correction & 31 & 29 & 15 & 0.48 \\
inspection & 236 & 219 & 183 & 0.72 \\
decision & 55 & 70 & 25 & 0.35 \\
information & 26 & 27 & 18 & 0.67 \\
coordination & 37 & 77 & 29 & 0.47 \\
approval & 120 & 76 & 66 & 0.63 \\
outside the library & 106 & 109 & 86 & 0.77 \\
\hline
all & 769 & 769 & 513 & \\
\hline
\end{tabular}

%% file: si-accuracy.tex
The harness of the measurement campaign records, with every timed case, the error of each
library's output against FFTW in double precision on the same input (Methods). Supplementary
Table~\ref{tab:accuracy} summarises the largest error over the rounds of each case, in units of the
machine epsilon of the precision, for the one-thread runs on the processors and the runs on the
graphics processors. FFTL's median error was \val{acc_fftl_median_range}~$\varepsilon$ across
platforms and precisions and never exceeded \val{acc_fftl_max}~$\varepsilon$. On the processors it
was at most twice the error of the most accurate other library in
\val{acc_m1_32_within2}--\val{acc_epyc_32_within2} of the cases in single and
\val{acc_m1_64_within2} in double precision. On the graphics processors in single precision FFTL
had the smallest median error of the libraries compared (\val{acc_m1gpu_32_fftl_median}~$\varepsilon$
on the Apple and \val{acc_a6000_32_fftl_median}~$\varepsilon$ on the NVIDIA graphics processor,
against \val{acc_a6000_32_cufft_median}~$\varepsilon$ for cuFFT and
\val{acc_a6000_32_vkfft_median}~$\varepsilon$ for VkFFT). In double precision on the NVIDIA graphics
processor its errors were slightly larger than those of cuFFT and VkFFT (median
\val{acc_a6000_64_fftl_median} against \val{acc_a6000_64_cufft_median} and
\val{acc_a6000_64_vkfft_median}~$\varepsilon$). The comparison with FFTW in double precision
bounds the sum of both libraries' errors. The package's own tests compare FFTL with a direct
discrete Fourier transform and, for 128-bit \texttt{BigFloat} input, at that precision; a
high-precision reference for the large sizes of the campaign was not computed.

\begin{table}[h]
  \centering\small
  \caption{\textbf{Accuracy.} Largest error over the rounds of each case against FFTW in double
  precision, in units of the machine epsilon ($2^{-23}$ single, $2^{-52}$ double precision): median,
  95th percentile and maximum over the cases. FFTW in double precision is the reference and is not
  listed. Measurement campaign of FFTL v0.2.0, processors with one thread.}
  \label{tab:accuracy}
  \input{tables/si-accuracy}
\end{table}

%% file: tables/si-accuracy.tex
\begin{tabular}{lllrrrr}
\hline
Platform & Precision & Library & Cases & Median & 95th pct. & Max \\
\hline
Apple M1 Max CPU & Float32 & FFTL & 341 & 1.4 & 2.6 & 3.9 \\
 &  & ducc0 & 268 & 1.4 & 2.3 & 3.0 \\
 &  & FFTW (MEASURE) & 341 & 1.4 & 2.3 & 3.2 \\
 &  & vDSP & 25 & 1.4 & 2.4 & 2.5 \\
Apple M1 Max CPU & Float64 & FFTL & 341 & 2.2 & 4.6 & 6.0 \\
 &  & ducc0 & 268 & 2.0 & 3.8 & 4.4 \\
 &  & vDSP & 16 & 2.1 & 3.9 & 3.9 \\
AMD EPYC 7763 CPU & Float32 & FFTL & 341 & 1.4 & 2.4 & 3.4 \\
 &  & ducc0 & 268 & 1.3 & 2.3 & 3.1 \\
 &  & FFTW (MEASURE) & 341 & 1.4 & 2.6 & 3.4 \\
AMD EPYC 7763 CPU & Float64 & FFTL & 341 & 2.2 & 4.0 & 4.8 \\
 &  & ducc0 & 268 & 1.8 & 3.7 & 4.5 \\
Apple M1 Max GPU & Float32 & FFTL & 337 & 1.5 & 2.6 & 3.3 \\
 &  & MPSGraph & 266 & 3.7 & 6.8 & 8.9 \\
 &  & VkFFT & 337 & 2.8 & 6.3 & 10.1 \\
NVIDIA RTX A6000 & Float32 & FFTL & 337 & 1.4 & 2.6 & 3.1 \\
 &  & cuFFT & 266 & 2.1 & 3.3 & 4.5 \\
 &  & VkFFT & 337 & 4.7 & 8.0 & 11.2 \\
NVIDIA RTX A6000 & Float64 & FFTL & 337 & 2.5 & 5.3 & 7.3 \\
 &  & cuFFT & 266 & 2.3 & 4.5 & 6.0 \\
 &  & VkFFT & 337 & 2.1 & 3.8 & 5.8 \\
\hline
\end{tabular}

%% file: tables/si-timeline.tex
\begin{tabular}{llp{0.62\textwidth}}
\hline
Date and time & Commit & Milestone \\
\hline
2026-10-31 21:23 & \texttt{48d9a56} & Package skeleton \\
2026-10-31 22:33 & \texttt{e2a1788} & One-dimensional complex FFT: generated kernels, Stockham chains, Bluestein \\
2026-10-31 22:50 & \texttt{a47f090} & Kernels for the primes up to 31 \\
2026-10-31 23:06 & \texttt{3115be6} & Multidimensional transforms \\
2026-10-31 23:27 & \texttt{f771c17} & Threads; four-step algorithm for long lines \\
2026-11-01 07:57 & \texttt{c11ecee} & x86 kernels (AVX2) \\
2026-11-01 09:29 & \texttt{1b0e87d} & Real-input and real-to-real transforms \\
2026-11-01 14:58 & \texttt{6de2b2a} & GPU transforms (Metal, then CUDA) \\
2026-11-01 18:11 & \texttt{25df000} & C library libfftl, compiled in trimmed mode \\
2026-11-01 19:13 & \texttt{67bfdf0} & Plans with the radix sequence as run-time data \\
2026-11-03 06:52 & \texttt{04c5f3b} & Real-to-real transforms on the GPU \\
2026-11-06 17:21 & \texttt{0eb1e07} & Version 0.1.0; repository made public \\
2026-11-06 20:54 & \texttt{3d179c0} & FFTW3 C interface of libfftl \\
2026-11-06 22:08 & \texttt{527036a} & FFTW3 Fortran interfaces \\
2026-11-07 16:50 & \texttt{90937ea} & Lengths with large prime factors: smooth part by the chain, Bluestein on the rest \\
2026-11-07 19:05 & \texttt{db33869} & First commit of an outside developer \\
2026-11-13 06:27 & \texttt{ebd03f9} & Looped kernel for the primes 17 to 73 (outside developer) \\
2026-11-13 21:32 & \texttt{b1097bc} & Rader's algorithm on the GPU \\
2026-11-15 14:37 & \texttt{1efbaf1} & Version 0.2.0 (tag), the version measured in this paper \\
\hline
\end{tabular}

%% file: si-codebook.tex
\paragraph{Corpus and unit.}
The corpus is every message of the author to a Claude Code session of the FFTL workspace or of
this paper's repository, from the first session (\val{proc_first_day}) to \val{cod_last_day}; messages
typed while the agent was busy (queued) count, reports of subagents and messages passed from one
session to another do not. The unit of coding is one message. The coder sees the message, its
time, the project and phase (1 up to the public release, 2 after it), and the agent's last text
before it. Pasted material (terminal output, logs) is replaced by a marker and not coded.

\paragraph{Dimension A: function.}
Each message gets every function it clearly has, at most two (``yes, and also measure against
VkFFT'': standard and approval). The primary function is the one listed first below; A9 is
therefore primary only for a bare approval.
\begin{description}
  \item[A1 goal] Sets or changes what is to be built or achieved: a feature, a transform kind, a
    platform, the scope of the library, a performance target, the freeze criteria.
  \item[A2 standard] Chooses what results are measured against: a competing library, the
    benchmark cases or lengths, a metric, a machine or thread count, the reference for accuracy,
    held-out sizes.
  \item[A3 rule] Sets a constraint on how the work is done: licences and clean room, code style
    and structure, testing and commit practice, notes and provenance, use of machines and other
    agents.
  \item[A4 correction] States that something the agent did, claimed or planned is wrong,
    insufficient or not wanted, with or without the remedy.
  \item[A5 inspection] Asks for a check, an explanation or evidence (``measure that'', ``why is
    this slower'', ``show me''), or reports a finding from the author's own reading of code,
    results or documentation.
  \item[A6 decision] Chooses between options the agent laid out, or answers a question of the
    agent with more than yes or no.
  \item[A7 information] Gives facts the agent could not know (hardware, people, events outside
    the session, the state of another session) without a directive.
  \item[A8 coordination] Hands work between sessions or agents, schedules machines, deals with
    usage limits, restarts or tooling of the sessions themselves.
  \item[A9 approval] Continues or approves without new content (``yes'', ``go on'', ``ok'').
  \item[A10 outside the library] Paper, letters, figures of the paper, conversation; the
    remaining dimensions are not coded.
\end{description}

\paragraph{Dimension B: initiative.}
\begin{description}
  \item[B1 author] The message raises a topic that is not in the agent's preceding text.
  \item[B2 response] The message reacts to a proposal, question or result in the agent's
    preceding text (every approval is a response).
  \item[B3 outside] The message passes on something from outside the session: other developers,
    an issue or pull request, another session or agent, a colleague.
\end{description}

\paragraph{Dimension C: subject.}
\begin{description}
  \item[C1 performance] Speed, memory, plan time, load time.
  \item[C2 correctness] Accuracy, bugs, tests, numerical behaviour.
  \item[C3 coverage] Transform kinds, sizes, platforms, interfaces, the C library.
  \item[C4 code] Structure, readability, size, review of the code.
  \item[C5 process] Notes, commits, provenance, machines, agents, release.
  \item[C6 documentation] User documentation and examples.
\end{description}

\paragraph{Gap episodes.}
Every gap in the ledger (Methods) is coded as an episode from the record (transcripts, Git,
benchmark files):
\begin{description}
  \item[measurable from] the first time a measurement in the record showed the gap against the
    reference it was later recorded against;
  \item[noticed by] agent, author, a test, or outside developers;
  \item[work started] the first commit or transcript action aimed at the gap;
  \item[started by] \emph{agent} when the agent took it up without an author message or work
    order naming it in the preceding exchange; \emph{author} when an author message named it;
    \emph{work order} when a brief from another session named it; \emph{outside} when an issue,
    pull request or outside report named it;
  \item[wait] work started minus measurable from, in hours;
  \item[outcome] closed, narrowed (ratio improved but below 1), open.
\end{description}
Missing features and review findings are coded the same way, with \emph{found by} in place of
\emph{noticed by}.

\paragraph{Reliability.}
Two language models code all messages and episodes, each with this codebook and the records
described above, one message or episode at a time and without the other's codes: GLM-5.3 Flash
(temperature 0) and Claude Haiku, a smaller model of the same family as the development agent.
Agreement is reported per dimension as Cohen's $\kappa$ with a 95\,\% bootstrap interval.
Disagreements are not resolved, and results are reported for both codings. For the episodes,
Claude Haiku is also told that a generic request (``do the performance work'') does not name a
gap, and to state the label of the decisive line.